\documentclass[11pt,letterpaper]{article}

\usepackage{amsmath}
\usepackage{mathtools}
\usepackage{iftex}
\ifPDFTeX
  \usepackage[T1]{fontenc}
  \usepackage[utf8]{inputenc}
  \usepackage[osf,p,ScaleSF=0.93]{libertinus}
  
  \usepackage[scaled=0.81]{GoMono}
  \usepackage{libertinust1math}
\else
  \usepackage{fontspec}
  \usepackage[warnings-off={mathtools-colon,mathtools-overbracket}]{unicode-math}
\fi

\usepackage[
  margin=1.08in,
  headheight=22pt,
  includeheadfoot,
  heightrounded
]{geometry}
\usepackage{microtype}
\usepackage{setspace}
\usepackage{booktabs}
\usepackage{array}
\usepackage{tabularx}
\usepackage{enumitem}
\usepackage[version=4]{mhchem}
\usepackage{xcolor}
\usepackage{graphicx}
\usepackage{tikz}
\usepackage{listings}
\usepackage{textcomp}
\usepackage{caption}
\usepackage{titlesec}
\usepackage{fancyhdr}
\usepackage[hang,flushmargin,bottom]{footmisc}
\usepackage{hyperref}
\usepackage[nameinlink,noabbrev]{cleveref}
\usepackage{titling}   
\usepackage{authblk}
\preauthor{\begin{center}\normalsize}
\postauthor{\par\end{center}}
\predate{\begin{center}\vskip -0.4em\normalsize}
\postdate{\par\end{center}}
\usepackage{siunitx}

\usepackage[
  backend=biber,
  style=nature,
  doi=true
]{biblatex}
\usetikzlibrary{arrows.meta,backgrounds,calc,fit,positioning}

\definecolor{ink}{HTML}{1D252C}
\definecolor{muted}{HTML}{66717A}
\definecolor{rule}{HTML}{B7C0C7}
\definecolor{accent}{HTML}{0B6E69}
\definecolor{accentdark}{HTML}{244C66}
\definecolor{codebg}{HTML}{F7F8F8}
\definecolor{linkblue}{HTML}{245C8A}
\definecolor{codetype}{HTML}{8A5A2B}

\hypersetup{
    pdftitle={An Algebraic Approach to Cheminformatics with the umol Library},
  pdfauthor={Dmitrij Rappoport},
  colorlinks=true,
  linkcolor=linkblue,
  citecolor=accentdark,
  urlcolor=accent
}

\setlist{leftmargin=2em,itemsep=0.15em,topsep=0.35em}

\titleformat{\section}
  {\large\sffamily\bfseries\color{ink}}
  {\thesection}
  {0.7em}
  {}
\titleformat{\subsection}
  {\normalsize\sffamily\bfseries\color{ink}}
  {\thesubsection}
  {0.7em}
  {}
\titleformat{\subsubsection}
  {\normalsize\sffamily\itshape\color{ink}}
  {\thesubsubsection}
  {0.7em}
  {}
\titlespacing*{\section}{0pt}{2.4ex plus 0.6ex}{1.0ex}
\titlespacing*{\subsection}{0pt}{1.8ex plus 0.4ex}{0.6ex}
\titlespacing*{\subsubsection}{0pt}{1.4ex plus 0.3ex}{0.4ex}

\renewcommand{\headrulewidth}{0.3pt}
\renewcommand{\headrule}{\hbox to\headwidth{\color{rule}\leaders\hrule height \headrulewidth\hfill}}

\lstdefinelanguage{Rust}{
  sensitive=true,
  morekeywords={
    as,async,await,break,const,continue,crate,dyn,else,enum,extern,false,fn,
    for,if,impl,in,let,loop,match,mod,move,mut,pub,ref,return,self,Self,
    static,struct,super,trait,true,type,unsafe,use,where,while
  },
  morekeywords=[2]{Option,Result,Some,None,Ok,Err,Vec,String},
  morecomment=[l]{//},
  morecomment=[s]{/*}{*/},
  morestring=[b]",
  morestring=[b]'
}

\lstdefinelanguage{EDN}{
  sensitive=true,
  morecomment=[l]{;},
  morestring=[b]",
  alsoletter={-?*!+_}
}

\lstdefinelanguage{TOML}{
  sensitive=true,
  morecomment=[l]{\#},
  morestring=[b]",
  alsoletter={-}
}

\lstdefinestyle{python}{language=Python,deletekeywords=[2]{apply}}

\newcommand{\umol}{\textsc{umol}}
\newcommand{\crate}[1]{\texttt{#1}}

\newcommand{\el}[1]{\ensuremath{\mathrm{#1}}}

\newcounter{principle}

\crefname{principle}{Principle}{Principles}
\Crefname{principle}{Principle}{Principles}
\newcommand{\principle}[2]{%
  \refstepcounter{principle}%
  \paragraph{\theprinciple.\ #2.}\label{#1}%
}

\title{\sffamily\bfseries An Algebraic Approach to Cheminformatics \\
with the \umol\ Library}
\author[1,2]{Dmitrij Rappoport}
\affil[1]{Dayhoff Labs, Inc., Cambridge MA 02140, USA}
\affil[2]{Department of Chemistry, University of California, Irvine CA 92697, USA}
\date{\normalsize dmitrij@rappoport.org\\[0.6em]\today}

\begin{document}

\maketitle

\begin{abstract}
\noindent The attributed undirected graph of atoms and localized bonds underlies cheminformatics,
reaction network studies, and much of the machine-learning work in chemistry. Several parts of
chemistry are standing exceptions to it. Stereo descriptors depend on a neighbor ordering the graph
leaves immaterial, and they change under modifications far from the atom carrying them; the aromatic
markers on ring atoms are coupled to one another; and compounds whose bonding does not fit the
localized model, among them triplet dioxygen, diborane, and ferrocene, have no faithful
representation. Such exceptions are usually read as facts about chemistry. We suspect they are facts
about the model. This paper describes \umol, a Rust library with Python bindings, built on two
extensions to that model. Typed attributed hyperedges, called overlays, carry aromatic systems,
stereo atoms and bonds, and dative, multicenter, and noncovalent bonds, leaving the topology an
ordinary attributed graph. The attributes of atoms, bonds, and overlays are placed in a lattice, so
that a concrete value, a set of admissible values, and an undetermined value are points of one order.
Matching, resolution, and validation become comparisons in that order, and molecules, structural
patterns, and reactions share one notation. A reaction is a left-hand side together with an ordered
list of deltas, and reactions compose and apply by the double-pushout construction, with the dangling
condition extended to overlays. The rules of manipulation are explicit, so algebraic laws hold
exactly and uniformly: manipulation preserves molecule integrity by construction, duplicates are recognized, and
reaction rules compose. We describe the design, the notation, and the trade-offs it accepts.
\end{abstract}

\section{Introduction}
\label{sec:intro}

In this paper, ``algebra'' is taken to mean both the specific subfields of modern algebra relevant
to the theory of chemical structure, namely, graph theory, relational algebra, and theory of posets
and lattices, and the broader notion of algebra as the manipulation of objects according to a set of
prescribed laws. For the purposes of this paper, algebra thus defines what chemical objects are,
which operations they allow, and how these operations compose. The standard representation of
molecular structures is the attributed undirected graph, with atoms as nodes and localized bonds as
edges. It underlies cheminformatics, automated synthesis prediction,
reaction network studies, and many other areas, including a large portion of AI applications in
chemistry. This particular conception of molecular structure is inherent in the textual
representations of molecules (SMILES~\cite{smiles,opensmiles}, MOL~\cite{ctfile}), substructures
(SMARTS), and reactions (SMIRKS)~\cite{daylight}, in the data models of cheminformatics software
(RDKit~\cite{rdkit}, ChemAxon~\cite{chemaxon}, OpenBabel~\cite{openbabel}, CDK~\cite{cdk},
Indigo~\cite{indigo}, M{\O}D~\cite{mod}), main chemical databases (CAS SciFinder~\cite{scifinder},
PubChem~\cite{pubchem}, Reaxys~\cite{reaxys}, ChemSpider~\cite{chemspider}, ChEMBL~\cite{chembl},
ZINC~\cite{zinc}), and model training datasets (GDB-13~\cite{gdb13}, GDB-17~\cite{gdb17},
USPTO~\cite{lowe2017}, Transition1x~\cite{transition1x}, OMol25~\cite{omol25}).\footnote{Product and
company names mentioned in this paper may be trademarks or registered trademarks of their respective
owners and are used for identification and comparison only, without implying endorsement.}
It is the proverbial water we swim in.

Although graphs have served as molecular representations for over 150
years~\cite{sylvester1878,polya1937} and are considered the natural language of chemistry, this
understanding always came with an asterisk. Take L-histidine as an example, a key proteinogenic
amino acid. The $\alpha$-carbon stereocenter is denoted by the counterclockwise arrangement of its
stereo ligands if we assign their ordering according to the CIP sequence rule~\cite{iupac1976}.
However, swap two ligands, or reduce the carboxyl group to a methyl group, and the notation changes
to clockwise. In the second case, the atom bearing the attribute is unchanged but the attribute has
to adjust to a non-local modification. This is intuitive for a trained chemist but it is a rule
violation for attributed graphs, in which the neighbor ordering is immaterial and an attribute
cannot depend on a distant part of the structure. The aromatic imidazole ring requires special
treatment, too; the aromatic markers on the ring atoms are coupled to each other, which makes graph
rewriting rules in aromatic systems dependent on ring size, in deviation from ordinary graph
rewriting. In compounds with more than one ring, such as naphthalene or biphenyl, atom markers
cannot convey how many disjoint aromatic systems are present and which ones are affected by graph
rewriting. Finally, many well-characterized chemical compounds are simply invisible to the graph
model. Such cheminformatics ``dark matter'' includes perfectly stable compounds whose bonding types
do not fit the localized bond model, for example, triplet \ce{O2}, diborane \ce{B2H6}, coordination
compounds such as heme B and ferrocene \ce{Fe(C5H5)2}. Some cheminformatics codes provide ad hoc
representations for these bonding situations but no well-defined manipulation rules.

These issues are well known to chemists: aromaticity, stereochemistry, and transition-metal compounds
are the parts of chemistry that practitioners agree are ``hard''. However, these standing exceptions
are usually taken as a fact about the chemistry and not the model. We suspect that the causation runs
the other way. There are good reasons to want algebraic laws to apply exactly and uniformly:
the ability to generate guaranteed valid molecular structures~\cite{polya1937}, identify structural
duplicates~\cite{heller2009}, or write reaction rules that compose~\cite{mod} is what makes
unsupervised computational exploration possible. However, as the above examples show, law adherence
is not achievable within the molecular graph model and, because the mismatch is fundamental to the
model, cannot be brought about by improved tooling, validation, or model training.

The influence of the molecular graph model can be observed throughout the cheminformatics and
computational chemistry ecosystem. The major cheminformatics libraries do not just store a molecular
graph; they enforce a model of what a molecule may be at the point of input. Normalization (referred
to as \emph{sanitization} in RDKit~\cite{rdkit}, the library synonymous with open-source
cheminformatics) rewrites structures with unusual valence, runs aromaticity perception as a matter
of course, and applies valence rules that decide which inputs count as valid. This notion of
valid molecules, which is strongly biased toward drug-like molecules, runs through the datasets
on which machine-learned models are trained. The chemical space enumerated by the GDB
databases~\cite{gdb13}, built to a fixed set of valence rules, was distilled into the QM7~\cite{qm7}
and QM9~\cite{qm9} datasets, which in turn underlie reaction and transition-state collections such
as those of Grambow et al.~\cite{grambow2020} and Transition1x~\cite{transition1x}.
A valence model chosen for database enumeration in 2009 thus persists, largely unexamined, in the
data used to train today's machine-learned interatomic potentials, and its biases propagate quietly
upward through featurizers, generative models, and benchmarks. The most recent datasets such
as Open Molecules 2025~\cite{omol25} and the universal interatomic potentials trained on it~\cite{uma}
incorporate the earlier transition-state data in their reaction training subset.

The key proposition of the \umol\ library\footnote{The recommended pronunciation for the library name
is micromole (\unit{\micro\mole}), commonly rendered as umol in plain text.}
and of this paper is that two extensions
are sufficient to make the molecular graph model fulfill algebraic laws concerning its topology and
atom and bond attributes. The first augments the molecular graph with a set of typed, attributed
hyperedges to represent the features that do not fit into the graph of atoms and localized bonds,
including aromatic systems, stereo atoms and stereo bonds, coordination and multicenter bonds, among
others. Hyperedges~\cite{berge1973} are a generalization of ordinary graph edges and may connect any number
of nodes instead of exactly two. We call these hyperedges \emph{overlays}, and, following the relational
reading developed below, treat each kind as a \emph{relation set}. The second addition places the
attribute values of atoms, of bonds, and of overlays into a lattice, an ordering that lets a
single vocabulary serve for concrete molecules, structural patterns, and reactions alike. Two terms
will recur throughout. We use \emph{molecular graph} and \emph{molecular topology} interchangeably
for the attributed undirected graph of atoms and localized bonds, reserving \emph{bond},
unqualified, for its localized edges; a \emph{molecular structure} is then a molecular topology
together with its overlays.

The split of the molecular topology and overlays simplifies them both. Because
aromaticity and stereochemistry are lifted out of the graph and into overlays, what remains is an
ordinary attributed graph with well-defined semantics, including graph rewriting, which the
special-case treatment of aromatic and stereo labels would otherwise obstruct. The molecular
topology also stays maximally compatible with the standard structural model of cheminformatics and
allows straightforward mapping to the existing body of data and tooling. On the other hand, the
overlays correspond to a relation set, or a table in the language of relational databases. The
foreign keys of that table refer to the atoms and bonds that participate in the overlay, which
the molecular graph model describes, for example, as aromatic atoms or chiral atoms.
In this way, we recognize the per-atom and per-bond annotations (aromaticity or stereo parity) as
\emph{materialized projections} of the overlays onto their participants. Keeping the localized bonds
in the graph instead of folding them into the relational model is an engineering choice: graph
traversal is a primitive operation on a graph but a sequence of table joins on a set of relations,
and the split between the two mirrors the everyday distinction between graph and relational
databases.

The \emph{attribute lattice} addresses a different concern about the language of chemistry, which is
divided between molecules (for example SMILES), the molecular patterns for substructure matching
(SMARTS), and rewriting rules for reactions (SMIRKS). Unifying these notations into one is known as
\emph{homoiconicity}, to borrow a term from functional programming languages, especially those in
the LISP lineage. We note that SMILES and SMARTS are already homoiconic since every valid SMILES
expression is also a valid SMARTS expression~\cite{daylight}. The attribute lattice goes one step
further: each node, edge, or hyperedge attribute can be a literal value, a set of admissible
values, or an undetermined value (wildcard). Examples of attributes are chemical element, charge,
number of unpaired electrons, or number of lone pairs for atoms, bond order, charge, and spin for
bonds, atomic $\pi$ electron contributions for aromatic systems, ligand orientation for stereo atoms
and bonds. The attribute values are then arranged in a set-inclusion lattice, an algebraic structure
with well-defined rules~\cite{davey2002} and recognizable semantics. Matching a pattern against a
molecule becomes a comparison in the lattice: the molecule matches when it \emph{refines} the
pattern. Resolving a partially defined molecular structure from an external source requires filling
in hydrogen counts on the organic subset, unpaired electrons, and lone pairs. With the
lattice structure present, \emph{resolution} becomes refinement in the same order, which carries an
underspecified structure toward a concrete molecule, also referred to as a \emph{ground term}.
Constraints such as atom degree and valence, familiar from SMARTS, are projections of the graph and
overlay relations onto atoms, and are tested by the same comparison. Reactions, finally, are
represented by a left-hand side together with an ordered list of changes, or \emph{deltas}.
Since the attributes live in the lattice, a concrete reaction and a reaction rule share one
representation, and their composition and application follow the double-pushout construction of
graph rewriting~\cite{ehrig2006}, with the dangling condition that governs deletion extended to
cover overlays.

Before turning to the basic principles and the functioning of \umol, we acknowledge the theoretical
and implementation work on which it draws. Adding higher-arity relations to the molecular graph
(XBE) was proposed by Ugi and coworkers~\cite{ugi1993} as an extension of their bond-electron (BE)
matrix notation~\cite{ugi1973}. Dietz suggested to use a flat notation for delocalized and
multicenter bonds~\cite{dietz1995} instead of hyperedges. Both XBE and the Dietz notation were
primarily designed as tools for structure representation. More recently, molecular structure has
been recast as an algebraic data type~\cite{goldstein2025}. The double-pushout construction and its
dangling condition come from the theory of algebraic graph transformation~\cite{ehrig2006}, and
their application to chemistry was pioneered by the M{\O}D system~\cite{mod}, which remains the
inspiration for this work; the treatment of graph attributes as lattice-valued constraints follows
the symbolic and attributed graph-transformation literature~\cite{orejas2011}. The relational and
homoiconic treatment of structure draws on ideas long established in functional programming and in
relational and logic-based data models. The chemf toolkit~\cite{chemf} showed the possibility of
implementing chemistry software in the functional programming style.

The contributions of \umol\ are the separation of a localized graph from relational overlays, the
lattice-valued attributes carried on both, and the single homoiconic representation of molecules,
patterns, and reactions that the combination makes possible. Taken together, they bring ``dark
matter'' compounds, including open-shell and electron-deficient compounds, delocalized and
multicenter bonding, and coordination complexes, within reach of the same well-defined operations as
ordinary molecules, and let molecules, patterns, and reactions be treated as one kind of object with
algebraic laws that hold exactly. This does not make the ``hard'' parts of chemical structure
suddenly easy; it does, however, isolate the complexity and give explicit rules of manipulation instead
of operational definitions. The remainder of the paper proceeds as follows. \Cref{sec:principles} discusses
the basic principles underpinning \umol. \Cref{sec:dsl} describes the notation, an EDN-based
external envelope with a compact string sublanguage for attributes, and \Cref{sec:primer} is a short
primer in the Python and Rust interfaces.
\Cref{sec:entities,sec:constraints,sec:validity,sec:lattice,sec:mutation,sec:reactions} then develop the
molecular topology and overlays, structural identity and the constraints derived from them, validity
and the chemistry model, the attribute lattice, mutation, and reactions in turn;
appendices give the Rust interface, a glossary, and a reference summary of
the notation.

\section{Basic Principles}
\label{sec:principles}

\principle{prin:topology}{Molecular Topology} The molecular graph is an attributed undirected simple graph
(no self-edges or parallel edges) with atoms as its nodes and localized bonds as its
edges~\cite{cayley1874,balaban1985,bonchev1991}. Localized bonds are the single, double, and triple
bonds that are not part of a delocalized system; this includes the $\sigma$ scaffold of aromatic
rings as well as the isolated double and triple bonds of ethene and ethyne. For brevity, bond
without further qualification always means a localized bond. Everything that does not fit this
picture, including delocalization, stereochemistry, coordination, is carried by the overlays
introduced next, so the topology itself remains an ordinary attributed graph.

\begin{figure}[t]
  \centering
  \begin{tikzpicture}[
      scale=1.2,
      atom/.style={circle, draw=ink, fill=white, inner sep=0pt, minimum size=5mm,
                   font=\small, line width=0.4pt},
      bond/.style={draw=ink, line width=0.7pt},
      olabel/.style={font=\footnotesize\sffamily, color=accentdark}]
    \node[atom] (N1)  at (-3.3, 0.8)  {N};
    \node[atom] (CA)  at (-2.4, 0.3)  {C};
    \node[atom] (CB)  at (-1.4, 0.6)  {C};
    \node[atom] (CO)  at (-2.7,-0.8)  {C};
    \node[atom] (OA)  at (-2.1,-1.65) {O};
    \node[atom] (OB)  at (-3.75,-1.0) {O};
    \node[atom] (CG)  at (-0.36,-0.09){C};
    \node[atom] (ND1) at ( 0.45, 0.5) {N};
    \node[atom] (CE1) at ( 1.26,-0.09){C};
    \node[atom] (NE2) at ( 0.95,-1.04){N};
    \node[atom] (CD2) at (-0.05,-1.04){C};
    \begin{scope}[on background layer]
      \node[fill=accent!12, rounded corners=5pt, inner sep=3pt,
            fit=(CG)(ND1)(CE1)(NE2)(CD2)] (arom) {};
      \node[draw=accentdark, dashed, line width=0.6pt, circle, minimum size=8.5mm] at (CA) {};
    \end{scope}
    \draw[bond] (N1)--(CA) (CA)--(CB) (CA)--(CO) (CO)--(OB) (CB)--(CG);
    \draw[bond] (CG)--(ND1) (ND1)--(CE1) (CE1)--(NE2) (NE2)--(CD2) (CD2)--(CG);
    \draw[bond] (CO)--(OA);
    \draw[bond] ($(CO)!0.2!(OA)+(0.1,0.075)$)--($(CO)!0.8!(OA)+(0.1,0.075)$);
    \node[olabel, anchor=west] at (1.55,0.5) {aromatic system};
    \node[olabel, anchor=south] at (-2.4,1.15) {stereo atom};
  \end{tikzpicture}
  \caption{The molecular topology (atoms and localized bonds) and overlays (aromatic system of the
      imidazole ring and the stereo atom) of the L-histidine molecule. The ring bonds are the ordinary
      single bonds of the $\sigma$ scaffold; the delocalization is represented by the aromatic system
      overlay. The stereo atom is of tetrahedral stereo type and includes the $\alpha$-\ce{C} site and
      the $\beta$-\ce{C}, carboxyl \ce{C}, \ce{N} atoms, and an implicit \ce{H} atom as stereo ligands.}
  \label{fig:topology-overlays}
\end{figure}
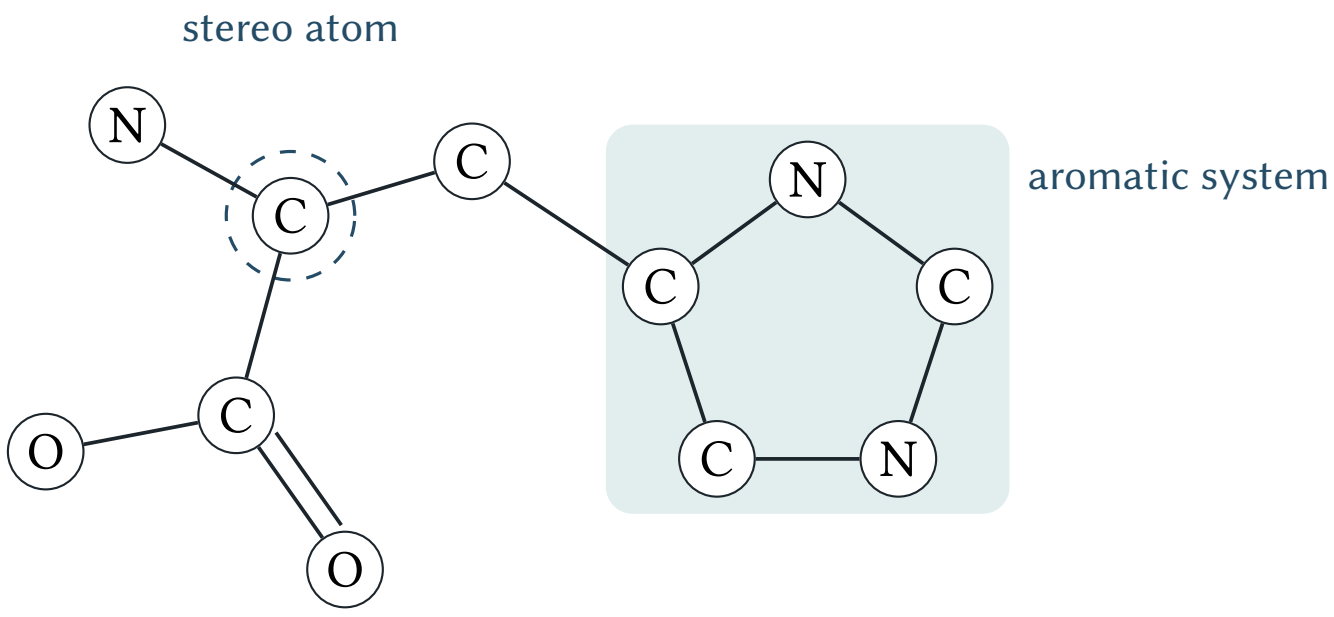

\principle{prin:overlays}{Relational Overlays} Everything lifted out of the topology is represented by typed,
attributed hyperedges~\cite{berge1973}, which we call overlays. A hyperedge joins any number of
atoms rather than exactly two, and each family of overlays behaves as a relation set, denoted
as a table in the theory of relational databases~\cite{codd1970,abiteboul1995}, whose rows record the
participating atoms together with overlay attributes (\Cref{fig:topology-overlays}).
The participants may be unordered, as in an aromatic system, or ordered, as in a stereo atom or
stereo bond, and the same construction covers coordination and multicenter bonds. The
attributes carry, for example, the per-atom $\pi$-electron contributions of an aromatic system
or the orientation label of a stereo element (the orbit of the ligand permutation group under
proper rotations).

\principle{prin:identity}{Identity} Two molecular structures are the same when their topologies are isomorphic
under a relabeling of atoms that also matches all attributes and overlays; the atom numbering itself
carries no meaning, in keeping with the convention that graphs are identified up to
isomorphism~\cite{diestel2017}. A canonical labeling turns this equivalence
into a decidable equality test, which is what makes structures hashable and lets duplicates
be detected~\cite{heller2009}. Because aromaticity and stereochemistry have been moved into
overlays, the topology is a proper attributed graph, and its canonical form can be computed with a
standard graph-canonicalization algorithm~\cite{mckay2014}, removing the aromaticity  or stereo
perception step as a prerequisite. That step is a hidden source of disagreement between toolkits:
because the canonical form depends on which aromaticity model was applied, the ``same'' molecule can
canonicalize differently under different models. In the split representation, the topology
canonicalizes independently of any such model, and the overlays are canonicalized on top of it.

\principle{prin:homoiconicity}{Homoiconicity} Molecules and the patterns that match them are written in the same
notation, differing only in how far their attributes are pinned down. We borrow this property
and terminology from the Lisp family of languages and from Clojure in particular~\cite{clojure}. An
attribute holding a concrete value (a literal, or ground term) belongs to a molecule; the same
attribute holding a set of admissible values, or an unspecified wildcard, belongs to a pattern. Thus
$\el{C}$ names a carbon atom, $\{\el{C}, \el{N}, \el{O}\}$ a pattern position matching any of the
three, and $\el{*}$ any atom at all. Reactions extend the same idea: a reaction is a left-hand side
together with a list of changes (deltas), so a concrete reaction and a reaction rule are once
more one kind of object. A single vocabulary therefore serves molecules, substructure queries, and
reactions alike.

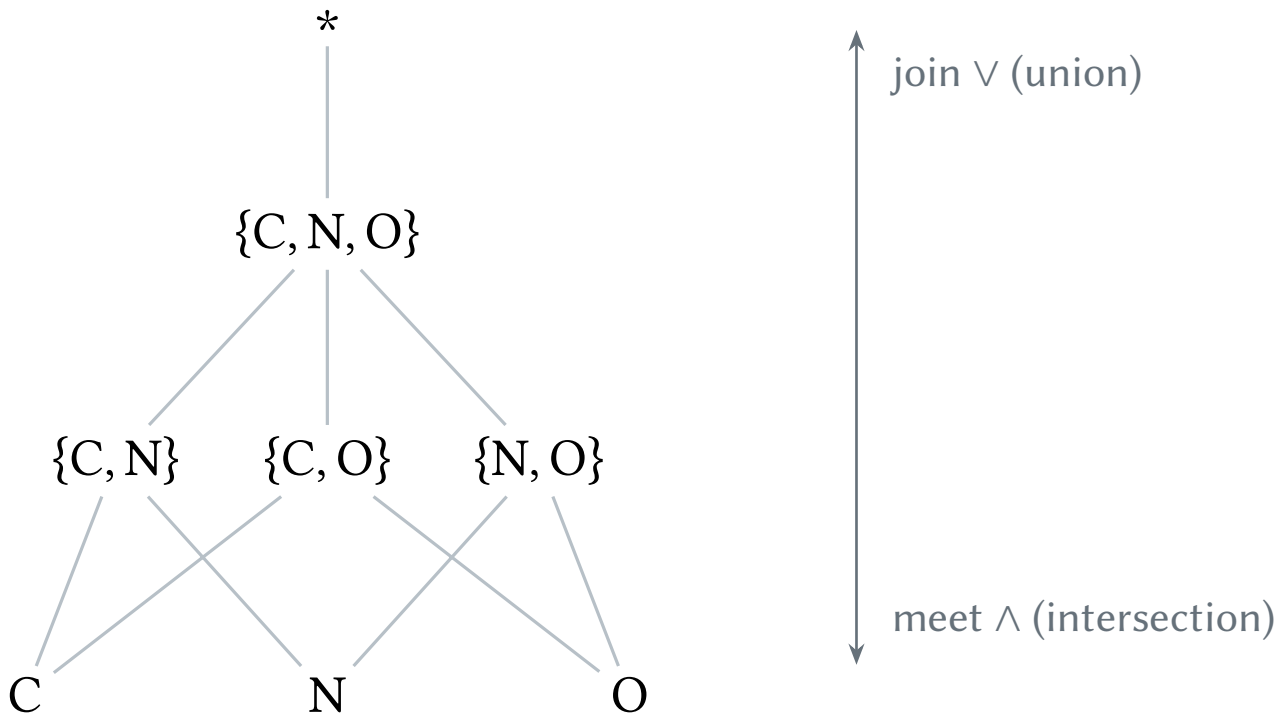
\begin{figure}[t]
  \centering
  \begin{tikzpicture}[
      hnode/.style={inner sep=2pt, font=\small},
      hedge/.style={draw=rule, line width=0.6pt}]
    \node[hnode] (C)   at (0,0)     {$\el{C}$};
    \node[hnode] (N)   at (2,0)     {$\el{N}$};
    \node[hnode] (O)   at (4,0)     {$\el{O}$};
    \node[hnode] (CN)  at (0.6,1.55){$\{\el{C},\el{N}\}$};
    \node[hnode] (CO)  at (2,1.55)  {$\{\el{C},\el{O}\}$};
    \node[hnode] (NO)  at (3.4,1.55){$\{\el{N},\el{O}\}$};
    \node[hnode] (CNO) at (2,3.05)  {$\{\el{C},\el{N},\el{O}\}$};
    \node[hnode] (S)   at (2,4.45)  {$\el{*}$};
    \draw[hedge] (C)--(CN) (C)--(CO) (N)--(CN) (N)--(NO) (O)--(CO) (O)--(NO);
    \draw[hedge] (CN)--(CNO) (CO)--(CNO) (NO)--(CNO);
    \draw[hedge] (CNO)--(S);
    \draw[{Stealth[length=4pt]}-{Stealth[length=4pt]}, muted, line width=0.5pt]
      (5.5,0.2)--(5.5,4.4);
    \node[font=\footnotesize\sffamily, color=muted, anchor=west] at (5.6,4.1)
      {join $\vee$ (union)};
    \node[font=\footnotesize\sffamily, color=muted, anchor=west] at (5.6,0.5)
      {meet $\wedge$ (intersection)};
  \end{tikzpicture}
  \caption{Part of the attribute lattice for the chemical element, ordered by set
  inclusion: single elements at the bottom, their unions above, and the wildcard $\el{*}$ as the top
  element. The meet of two values is their intersection (downward) and the join their union
  (upward). The empty-set bottom is omitted.}
  \label{fig:lattice}
\end{figure}

\principle{prin:lattice}{Attribute Lattice} The attribute values form a partially ordered set (poset) under set
inclusion~\cite{davey2002}. The chemical element, for instance, is ordered as $\el{C} \prec
\{\el{C}, \el{N}, \el{O}\} \prec \el{*}$, where $\el{*}$ is the element wildcard and $\prec$ denotes
the partial ordering relation (\Cref{fig:lattice}). A poset differs from a total ordering such as
the natural numbers in that not all pairs of objects are comparable: $\el{C} \nprec \el{N}$ and
$\el{N} \nprec \el{C}$. For two elements $a$ and $b$ of a poset $\mathcal{P}$, the meet $a \wedge b$
is their greatest lower bound ($a \wedge b \prec a$ and $a \wedge b \prec b$) and the join $a \vee
b$ their least upper bound. For $a = \{\el{C}, \el{N}\}$ and $b = \{\el{N}, \el{O}\}$, the meet is
$a \wedge b = \el{N}$ and the join is $a \vee b = \{\el{C}, \el{N}, \el{O}\}$; when both exist for
every pair, the poset is a lattice. A pattern $a$ matches a value $b$ when $a \wedge b = b$, that
is, when $b$ refines $a$. This order is defined on attribute values, and componentwise on individual
atoms, bonds, and overlays. Topology matching uses subgraph isomorphism; attribute matching uses
the lattice order.

\principle{prin:constraints}{Constraints} Molecular patterns like SMARTS constrain atomic properties such as degree,
valence, and the like. These properties are projections of the edge and hyperedge relations onto the
atoms~\cite{abiteboul1995}. The degree of an atom is the number of incident edges; its localized valence
is the sum of the incident bond orders. The same construction extends to overlays: the aromatic
valence of an atom is its $\pi$-electron contribution to an incident aromatic system. In the
imidazole ring of \Cref{fig:topology-overlays}, the aromatic valence of the pyridine-type nitrogen is
one and that of the pyrrole-type nitrogen is two, and summing the contributions around the ring gives
the six $\pi$ electrons of an aromatic sextet. The same projection may be asserted as a constraint in a
pattern or computed from a concrete structure, and in either case it is compared in the sense of the
attribute lattice.

\principle{prin:validity}{Validity} The question whether a molecule representation is valid has two parts. One
verifies physical invariants such as electron counts per atom, bond, or overlay, which must be
satisfied by all molecules, regardless of structural model. The other is model-dependent validation,
which applies a defined \emph{chemistry model} including the choice of valence rules, aromaticity
definitions, and admissible stereo kinds. The common organic chemistry conventions are
encoded as SMILES normal valence rules~\cite{opensmiles} and as Daylight and other aromaticity
models~\cite{daylight,rdkit}. They constitute one particular set of definitions: some set of rules
might reject diborane \ce{B2H6} or ferrocene \ce{Fe(C5H5)2} molecules, while another chemistry model
would validate them.

\principle{prin:delta}{Delta Algebra} A delta encodes a change to a structure: adding or removing
atoms, bonds, or overlays, or modifying their attributes. These are the primitive operations of
graph and hypergraph rewriting. Each delta denotes a function on structures, and an ordered list of
deltas denotes the composition of those functions, which are executed in order. Every delta has an
inverse, which is again a delta, and inverting twice returns the original. A principal use of deltas
is in defining reactions.

\principle{prin:dpo}{Double-Pushout Rewriting} A reaction is a left-hand side (LHS) molecule together with an
ordered list of deltas. Both the LHS molecule and the deltas share attribute definitions and the
attribute value lattice; as a result, concrete reactions and reaction rules are homoiconic.
Reactions compose into one or more combined reactions, and a reaction applies to a molecule to yield
one or more products. Throughout, an extended dangling condition holds: a rule deleting an atom or bond is
admissible only if it also deletes every bond and overlay in which it participates. Removing
the acidic hydrogen of a carboxyl group, for instance, must also account for the bond that hydrogen
terminated. This is the double-pushout construction of algebraic graph rewriting~\cite{ehrig2006},
whose application to chemistry was established by the M{\O}D system~\cite{mod} and extended here to overlays.
The proton transfer \ce{NH3 + HCl -> NH4+ + Cl-} is written as such a rule in \Cref{fig:dsl-reaction}.

\section{Notation}
\label{sec:dsl}

\umol\ uses a domain-specific language (DSL) as an external representation of its data model
with two layers: an outer envelope in the extensible data notation (EDN)~\cite{edn,clojure}, which
encodes its shape, and a compact string sublanguage that fills in the per-entity attributes.
EDN is the data notation developed for the Clojure language~\cite{clojure} and used to express
database queries~\cite{datomic}, among other applications. In contrast to other structured data
formats, it uses keywords, for example, \texttt{:atoms}, \texttt{:bonds}, \texttt{:stereo-atoms}, to
identify structural elements rather than using strings as JSON does. Its collection syntax makes
nested structures explicit. However, EDN is far less widely implemented than those formats, and
\umol\ provides its own EDN parsing and rendering library to support the notation. For the full
EDN syntax documentation, see~\cite{edn}.

\begin{figure}[t]
\begin{lstlisting}[language=EDN]
{:atoms [[:O "O"] [:C "C"] [:CA "C#h"] [:CB "C#h2"] [:CG "C"] [:CD2 "C#h"]
         [:NE2 "N#h"] [:CE1 "C#h"] [:ND1 "N"] [:N "N#c+#h3"] [:OXT "O#c-"]]
 :bonds [[:O :C :double] [:C :CA :single] [:CA :CB :single] [:CB :CG :single]
         [:CG :ND1 :single] [:CG :CD2 :single] [:CD2 :NE2 :single]
         [:NE2 :CE1 :single] [:CE1 :ND1 :single] [:CA :N :single] [:C :OXT :single]]
 :aromatic-systems [{:atoms [:CG :CD2 :NE2 :CE1 :ND1] :attrs "[1,1,2,1,1]"}]
 :stereo-atoms [{:site :CA :ligands [:C :CB :N [:h :CA]] :attrs :ccw}]}
\end{lstlisting}
\caption{L-histidine zwitterionic form of \Cref{fig:topology-overlays} in the \umol\ notation. Keywords
         \texttt{:O}, \texttt{:C}, \ldots denote atom ids. Localized bond orders are written in keyword
         notation \texttt{:single}, \texttt{:double}. The imidazole aromatic system is defined along
         with per-atom $\pi$-electron contributions. The $\alpha$-\ce{C} stereo atom includes
         the orientation with respect to the fixed ligand ordering.}
\label{fig:dsl-edn}
\end{figure}

A molecule is a single EDN map keyed by relation keywords. Maps are equivalent to objects in JSON or
dicts in Python and are written between curly braces \{\hspace{1ex}\}. Vectors are like arrays in
JSON or Python lists and use brackets [\hspace{1ex}]. Whitespace serves as a separator throughout.
Only the \texttt{:atoms} key is required, while \texttt{:bonds} and overlay keys, for example,
\texttt{:aromatic-systems}, \texttt{:stereo-atoms}, \texttt{:dative-bonds}, are optional. The \texttt{:atoms}
vector contains atom definitions in the string sublanguage (\texttt{"C\#h3"}), with optional
identifiers to simplify symbolic references (\texttt{[:C "C\#h3"]}) in bonds and overlays.
\texttt{:bonds} is a vector of triples with the atom references and the bond type string.
Overlays specify their participating atoms by role and carry an \texttt{:attrs} payload.
\Cref{fig:dsl-edn} shows L-histidine zwitterion in the DSL notation, including the aromatic system
and stereo atom notations.

Inside the strings is the second layer. An atom string begins with the element, followed by any
number of predicates, marked by single-letter hash tags: \texttt{C\#h3} is a carbon with three
implicit hydrogens and \texttt{N\#c+} a nitrogen with a positive formal charge. Inherent atom fields
(\texttt{\#c} charge, \texttt{\#h} implicit hydrogens, \texttt{\#n} lone pairs, \texttt{\#u}
unpaired electrons and \texttt{\#s} spin multiplicity) and constraints (\texttt{\#v} valence,
\texttt{\#a} aromatic valence, \texttt{\#D} degree, \texttt{\#H} total hydrogens) are represented by
the same syntax. The value one following numerical fields or constraints can be omitted, that is,
\texttt{O\#h} and \texttt{O\#h1} notations are equivalent.

The bond string consists of its order and constraints (\texttt{1}, \texttt{2}, \texttt{3} for
localized single, double, and triple bonds, respectively, \texttt{1\#a} for a localized bond with an
aromatic constraint). Because the localized bonds in an aromatic ring only include the
$\sigma$-scaffold, their localized bond order is always 1. Common bond types can alternatively be
written as keyword shorthands (\texttt{:single}, \texttt{:double}, \texttt{:triple}, \texttt{:aromatic}).

An overlay's \texttt{:attrs} string carries the overlay attributes such as the atomic $\pi$-electron
contributions in an aromatic system in the order of the participating atoms. The stereo atoms and
bonds carry their kind and configuration. Some examples are shown in \Cref{tab:string-dsl}, and
\Cref{sec:spec} is a reference summary of the grammar; the normative specification is distributed
with the library, as is a formalization of the SMILES syntax \umol\ accepts. As required by homoiconicity, any leading positions or
tagged predicates may contain the full value lattice for the respective attribute type, including
concrete values (\texttt{\#h3}), sets (\texttt{\#h\{1,2\}}), or wildcards (\texttt{\#h*}). For
finite sets, set exclusions are also valid syntax (\texttt{!H}). 

Reactions are written in the same notation. A reaction rule is a left-hand side molecule together
with an ordered list of \texttt{:deltas} that describe the reaction. \Cref{fig:dsl-reaction}
illustrates the notation for the proton transfer reaction \ce{NH3 + HCl -> NH4+ + Cl-},
which consists of \ce{N-H} bond formation, \ce{H-Cl} bond break, and changes to atomic charges.
The right-hand side follows by applying the deltas in order. We discuss the rule composition and
application in \Cref{sec:reactions}.

\begin{table}[t]
\centering
\caption{Selected attribute strings for atoms, bonds, and overlays.}
\label{tab:string-dsl}
\begin{tabular}{@{}lll@{}}
\toprule
Entity & String & Meaning \\
\midrule
Atom            & \texttt{"C"}             & carbon, no further attributes fixed \\
                & \texttt{"C\#h3"}         & three implicit hydrogens \\
                & \texttt{"N\#c+"}         & a positive formal charge \\
                & \texttt{"C\#h*"}         & hydrogen count unconstrained (pattern) \\
                & \texttt{"\{C,N\}"}       & element carbon or nitrogen (pattern) \\
                & \texttt{"!H"}            & element not hydrogen (pattern) \\
                & \texttt{"*\#h2"}         & element wildcard, two implicit hydrogens (pattern) \\
\midrule
Bond            & \texttt{"1"} / \texttt{:single} & single bond \\
                & \texttt{"1\#a"} / \texttt{:aromatic} & single bond coincident with aromatic system \\
                & \texttt{"*"}           & undetermined order (pattern) \\
\midrule
Aromatic system & \texttt{"[1,1,2,1,1]"} & $\pi$ contributions by atom \\
                & \texttt{"*"}           & $\pi$ contributions undetermined (pattern) \\
\midrule
Stereo atom     & \texttt{"Th0"} / \texttt{:ccw} & tetrahedral, counterclockwise \\
                & \texttt{"Th*"}         & tetrahedral, ordering undetermined (pattern) \\
\bottomrule
\end{tabular}
\end{table}

\begin{figure}[t]
\begin{lstlisting}[language=EDN]
{:lhs {:atoms [[:N "N#h3"] [:H "H"] [:Cl "Cl"]]
       :bonds [{:id :hcl :atoms [:H :Cl] :attrs :single}]}
 :deltas [{:bond {:add [:N :H :single]}} {:bond {:remove :hcl}}
          {:atom {:modify [:N "#c+"]}} {:atom {:modify [:Cl "#c-"]}}]}
\end{lstlisting}
\caption{The proton transfer \ce{NH3 + HCl -> NH4+ + Cl-} as a reaction rule: a left-hand side
molecule (ammonia together with hydrogen chloride) and an ordered list of deltas that add the
\ce{N-H} bond, remove the \ce{H-Cl} bond, and set the two formal charges. The right-hand side is
obtained by applying the deltas in order.}
\label{fig:dsl-reaction}
\end{figure}

\section{\umol\ Primer}
\label{sec:primer}

\umol\ is implemented as a Rust library with Python bindings. The Python interface tracks the Rust
implementation closely, the only deviations allowed are for writing more idiomatic Python. The key
data types are \texttt{Molecule} and \texttt{Reaction}. A molecule pattern is also a
\texttt{Molecule}, and a reaction rule is also a \texttt{Reaction}. This section gives a short tour of
a few common tasks: reading a SMILES string and writing the notation of \Cref{sec:dsl}, searching for
a substructure, computing a fingerprint, and combining, splitting, applying, and composing reactions.
Structures are read from SMILES, from the MOL and SDF formats of the chemical table
file family~\cite{ctfile}, and from the notation of \Cref{sec:dsl}.
The examples are given in Python; the corresponding Rust calls are collected in
\Cref{sec:rust-primer}.

\paragraph{Getting started.} The Python package is published on PyPI and can be installed using
\texttt{pip}, after which it is imported as \texttt{umol}.
\begin{lstlisting}
pip install umol-py
\end{lstlisting}
The Rust crates and their dependency declarations are given in \Cref{sec:rust-primer}. The version at
the time of writing is 0.12.0; \umol\ is in alpha testing, and the interfaces described here may still
change.

\paragraph{Reading SMILES.} A molecule is read from SMILES representation with the
\texttt{from\_smiles} class method, which parses the input and then resolves it under a default
chemistry model (\Cref{sec:validity}). Resolution fills in the implicit details, for example, atom
charge, number of unpaired electrons and implicit hydrogen atoms. Resolution takes advantage of the
attribute lattice and is described in more detail in \Cref{sec:lattice}. Passing \texttt{resolve=False}
skips resolution.
\begin{lstlisting}[style=python]
from umol import Molecule

mol = Molecule.from_smiles("CCO")   # ethanol: 3 atoms, 2 bonds
unresolved = Molecule.from_smiles("CCO", resolve=False)
\end{lstlisting}

\paragraph{Reading \umol\ notation.} Structures whose bonding does not fit the localized bond model
have no SMILES representation. Diborane contains two multicenter (3c-2e) bonds and can be read from
the notation of \Cref{sec:dsl} that specifies the multicenter bonds overlays, each consisting of the
list of atom participants and their respective electron counts.
\begin{lstlisting}[style=python]
diborane = Molecule.parse('''
  {:atoms ["B" "H" "B" "H" "H" "H" "H" "H"]
   :bonds [[0 4 "1"] [0 5 "1"] [2 6 "1"] [2 7 "1"]]
   :multicenter-bonds [{:atoms [0 1 2] :attrs "[1,1,0]"}
                       {:atoms [0 3 2] :attrs "[0,1,1]"}]}''')
\end{lstlisting}
The four terminal \ce{B-H} bonds are localized bonds. \Cref{sec:entities} expands on the
representation and manipulation of multicenter bonds, dative/coordination bonds, and noncovalent bonds.

\paragraph{Writing \umol\ notation.} Rendering a molecule back to the notation of \Cref{sec:dsl} is
the inverse of the parsing operation.
\begin{lstlisting}[style=python]
text = mol.render()                     # str(mol) is equivalent
\end{lstlisting}
The keywords and atom aliases included in the notation (\Cref{fig:dsl-edn}) are omitted by the
unqualified rendering command. To preserve them across a round trip, parsing and rendering carry
them as explicit metadata.
\begin{lstlisting}[style=python]
mol, metadata = Molecule.parse_with_metadata(text)
text = mol.render_with_metadata(metadata)
\end{lstlisting}

\paragraph{Writing SMILES.} The \texttt{to\_smiles} method renders the molecule as SMILES under the
default chemistry model (\Cref{sec:validity}). Aromatic systems are projected onto atom and bond
assertions, and SMILES stereo markers are derived from explicit stereo atoms and bonds. Features
not supported by SMILES produce an error.
\begin{lstlisting}[style=python]
smiles = mol.to_smiles()
\end{lstlisting}

\paragraph{Depiction as SVG.} \umol\ offers a simple black-and-white SVG molecule depiction that
supports atom annotations, tetrahedral wedges and hashes, cis/trans geometry, and aromatic-system
contours. The molecule layout is performed by the BSD-licensed CoordGen library by
Schr{\"o}dinger~\cite{coordgen}.
\begin{lstlisting}[style=python]
from pathlib import Path

adenine = Molecule.from_smiles("NC1=NC=NC2=C1N=CN2")  # 9H-adenine, Kekule form
drawing = adenine.depict()
Path("adenine.svg").write_text(drawing.render_svg(), encoding="utf-8")
\end{lstlisting}

\paragraph{Choosing a chemistry model.} Reading from SMILES representation may also supply a
chemistry model to be used in resolution. The chemistry model defines the universe of valid
molecules, including accepted atomic valence states, aromaticity models, and allowed types of stereo
elements, see \Cref{sec:validity}. The example below excludes pentavalent phosphorus, in contrast to
the permissive default chemistry model. The atom-typing candidate source enumerates the admissible
valence states of each element, so an atom outside the enumeration is a contradiction; the
counts-based source instead treats its table entries as saturation targets that govern implicit
hydrogen filling, and reads over-target input as saturated.
\begin{lstlisting}[style=python]
from umol import (
    AtomTypeRegistry, ChemistryModel, ValenceCandidateSource, ValenceModel, ValenceTieBreak,
)

STRICT_REGISTRY = """
[P]
3 = ["P #n #v3"]

[F]
1 = ["F #n3 #v"]
"""

default = ChemistryModel.default()
strict = ChemistryModel(
    connectivity=default.connectivity,
    valence=ValenceModel(
        candidates=ValenceCandidateSource.AtomTyping(
            registry=AtomTypeRegistry.from_toml(STRICT_REGISTRY)
        ),
        tie_break=ValenceTieBreak.Strict,
    ),
    aromaticity=default.aromaticity,
    stereo=default.stereo,
)

Molecule.from_smiles("FP(F)F", chemistry_model=strict)          # accepted
Molecule.from_smiles("FP(F)(F)(F)F", chemistry_model=strict)    # umol.ContradictionError:
                          # no atom-typing match for AtomId(1) (element P, charge Some(0))
\end{lstlisting}

\paragraph{Substructure search.} A pattern is an ordinary molecule with open attribute definitions
(\Cref{sec:dsl}); matching it against a host returns the occurrences, each represented by a
correspondence map between the pattern entities and the host entities they matched, including overlays.
The example below distinguishes the two nitrogen atoms of the imidazole ring in L-histidine
by their aromatic valence, which is two for the pyrrole and one for the pyridine nitrogen atom.
\begin{lstlisting}[style=python]
histidine = Molecule.from_smiles("O=C([C@H](Cc1c[nH]cn1)[NH3+])[O-]")

pyrrole_n  = Molecule.parse('{:atoms ["N#a2"]}')  # contributes two pi electrons
pyridine_n = Molecule.parse('{:atoms ["N#a"]}')   # contributes one
aromatic_n = Molecule.parse('{:atoms ["N#a+"]}')  # any aromatic contribution
any_n      = Molecule.parse('{:atoms ["N"]}')

len(pyrrole_n.substructure_matches(histidine))      # 1
len(pyridine_n.substructure_matches(histidine))     # 1
len(aromatic_n.substructure_matches(histidine))     # 2
len(any_n.substructure_matches(histidine))          # 3, including ammonium
\end{lstlisting}
Each match is a correspondence; \texttt{match.atoms.matched\_pairs} lists the pattern-to-host atom
pairs, and the per-family maps \texttt{match.bonds}, \texttt{match.aromatic\_systems}, and so on
relate the remaining entities. Correspondences reverse and compose, so a chain of operations can be
followed from end to end. The overlay families themselves are developed in \Cref{sec:entities}, the
constraints in \Cref{sec:constraints}, and the definition of matching within the attribute lattice is
described in \Cref{sec:lattice}.
Instead of treating the choice of algorithm as an implementation detail, \umol\ makes it explicit and
allows algorithm selectors for the matching algorithm and the subgraph isomorphism algorithm to be
passed as configuration. Depending on the specific molecular task, different algorithmic choices
might be preferable. The configuration chosen below uses the overlay-augmented incidence graph of
the molecular structure (representing overlays as pseudonodes) for the substructure search, 
and the Ray--Kirsch algorithm~\cite{raykirsch1957} for the subgraph isomorphism
enumeration.\footnote{The other subgraph isomorphism selectors are the VF2 algorithm
variant~\cite{cordella2004} optimized for molecular graphs in the RDKit implementation~\cite{rdkit},
bit-parallel RI-DS algorithm~\cite{bonnici2017}, and a Glasgow-style constraint programming
solver~\cite{mccreesh2020}. The use of the Ray--Kirsch algorithm for molecular substructure
searches was proposed by Mayfield and Sayle~\cite{mayfield2019}.}
\begin{lstlisting}[style=python]
from umol import (SubstructureSearchConfig, SubstructureMatchAlgorithm,
                  SubgraphIsomorphismAlgorithm)

config = SubstructureSearchConfig(
    match_algorithm=SubstructureMatchAlgorithm.Incidence(),
    subgraph_isomorphism_algorithm=SubgraphIsomorphismAlgorithm.RayKirsch(),
)
matches = aromatic_n.substructure_matches(histidine, config=config)
\end{lstlisting}

\paragraph{Fingerprints.} Here, we construct the extended-connectivity
fingerprint~\cite{rogers2010} for two isomeric molecules, and compute their Tanimoto similarity.
The similarity coefficients used for comparing fingerprints are reviewed in~\cite{willett1998}.
\begin{lstlisting}[style=python]
from umol import HashedFingerprintConfig

ecfp = HashedFingerprintConfig.Ecfp(radius=2)    # ECFP4
a = Molecule.from_smiles("CCO").hashed_fingerprint(config=ecfp).fold(2048)
b = Molecule.from_smiles("COC").hashed_fingerprint(config=ecfp).fold(2048)
similarity = a.tanimoto(b)                       # 0.1111
\end{lstlisting}
The published ECFP algorithm leaves both the fingerprint width and the hashing scheme open. In
\umol\ the two are separate operations: atom environments are hashed into feature identifiers, and
folding to a bit vector of a chosen width follows. The identifiers are 64-bit \texttt{XXH3}
digests~\cite{xxhash} taken with a fixed seed.\footnote{The scheme is named \texttt{Xxh3Width64V1}.
Every digest is taken with the fixed seed \texttt{0xECF05EED00000001}. The seed identifier of an
atom is the digest of its Daylight invariants written little-endian; each refinement round then
digests the round index, the current identifier, and the neighboring (bond, identifier) pairs,
also little-endian.}
The scheme is machine-independent and versioned: a change to it appears as a new name rather than as
a silent difference in identifiers.

\paragraph{Combining and splitting.} A reaction in \umol\ transforms a left-hand (reactant) side
into a right-hand (product) side. Either side may consist of several disconnected components.
Reactions of higher molecularity are handled by combining the reactants into a left-hand side graph prior
to the reaction application and recovering the products by splitting the right-hand side graph into
disconnected components, as described in \Cref{sec:reactions}.
\begin{lstlisting}[style=python]
ammonia = Molecule.from_smiles("N")
hydrogen_chloride = Molecule.from_smiles("Cl")
combined = ammonia.combine(hydrogen_chloride)    # one structure, two components
components = combined.split()                    # two molecules
\end{lstlisting}

\paragraph{Reaction application.} A reaction (\Cref{fig:dsl-reaction}) applies to the concrete (host)
molecule, yielding one product molecule per match. The reaction may be constructed from a reaction
SMILES, as shown below for the Paal--Knorr synthesis, or from the \umol\ notation. The mutating
operations (deltas) of the reaction and their application are described in
\Cref{sec:reactions}.
\begin{lstlisting}[style=python]
from umol import Reaction

# one carbonyl oxygen becomes the ring oxygen; the other leaves as water
rule = Reaction.from_reaction_smiles(
    "[CH3:1][C:2](=[O:3])[CH2:4][CH2:5][C:6](=[O:7])[CH3:8]"
    ">>[CH3:1][c:2]1[cH:4][cH:5][c:6]([CH3:8])[o:3]1.[OH2:7]"
)

diketone = Molecule.from_smiles("CC(=O)CCC(=O)C")    # hexane-2,5-dione
products = list(rule.apply(diketone))
product, correspondence = list(rule.tracked_apply(diketone))[0] 
                                                     # product and correspondence
\end{lstlisting}
The reaction SMILES is resolved into deltas, including the addition of the furan aromatic system
\texttt{\{:aromatic-system \{:add \{:atoms [1 3 4 5 2] :attrs "[1,1,1,1,2]\#c0\#u0\#s"\}\}\}}.
Tracked application returns a correspondence between the host and product.

Applying a reaction produces the right-hand side as a single graph, all reaction applications
are unimolecular and have a single product. The \texttt{react} operation applies the reaction and
splits the result, returning the product components of each match. For several reactants,
\texttt{react\_all} combines them first and runs the same pipeline in one call.
\begin{lstlisting}[style=python]
product_sets = list(diketone.react(rule))    # one list of products per match
len(product_sets[0])                         # 2 (furan and water)
\end{lstlisting}

\paragraph{Composing reactions.} Two reactions compose into a list of composite reactions according
to the rule algebra shown in \Cref{sec:reactions}, one for each admissible overlap between the
right-hand (product) side of the first reaction and the left-hand (reactant) side of the second.
\begin{lstlisting}[style=python]
composites = first.compose(second)    # one reaction per admissible overlap
\end{lstlisting}
Applying the composites to a molecule gives the same products as applying the first reaction and then
the second. Collecting both sets of products and comparing them:
\begin{lstlisting}[style=python]
sequential = {str(product.canonicalize()) for intermediate in first.apply(host)
                                          for product in second.apply(intermediate)}
composed = {str(product.canonicalize()) for composite in composites
                                        for product in composite.apply(host)}
sequential == composed    # True
\end{lstlisting}
The two collections agree as sets of products. They need not agree in multiplicity: a symmetric
substrate or a repeated overlap can reach the same product by more than one route on one side and
not on the other.

\section{Molecular Topology and Overlays}
\label{sec:entities}

The distinction between the topology and overlays is fundamental, as \Cref{fig:topology-overlays}
shows. The molecular topology is defined by atoms and localized covalent bonds, while all other
structural features are lifted into overlays. With this definition, molecular topology is an
attributed undirected simple graph, and the algebraic laws of graphs, including graph rewriting,
apply to it without qualification. Each overlay kind can be understood as an attributed hyperedge,
or, alternatively, as a relation set (table). Each table row is an entity consisting of foreign keys
into the molecular topology features (atoms and bonds), which are referred to as
\emph{participants}, and a set of attributes (columns)~\cite{codd1970,abiteboul1995}. The entity
kinds differ in the organization of the participant set; the participants of aromatic systems and
multicenter bonds are equivalent and unordered; the ligands in stereo atoms and stereo bonds form an
ordered sequence; the participants of dative bonds and stereo atoms and bonds split into distinct
roles (donors and acceptor for dative bonds, stereo site and ligands for stereo atoms and bonds). As
mentioned in the introduction, folding localized bonds into the relational structure would increase
the uniformity of the model, but at the cost of efficient graph traversal, substructure search, and
rewriting algorithms, and was rejected.

\Cref{tab:entities} lists the entity kinds, that is, atoms, bonds, and six overlay kinds. Aromatic
systems and multicenter bonds share a shape but differ in the chemistry they describe and in their
perception algorithms. Noncovalent bonds are characterized as overlays despite their binary shape
because their dissociation energies and chemical properties are distinct from those of localized
covalent bonds. The ordering of the stereo ligands provides a fixed frame for defining the configuration
index. A ligand frame may name a position that is not an atom of the graph: an implicit hydrogen,
written \texttt{[:h a]}, or a lone pair, \texttt{[:lp a]}. Lone-pair ligands participate in the
stereochemistry of sulfoxides~\cite{iupac1976}.

\begin{table}[t]
\centering
\caption{The entity kinds of a molecular structure with their participants and attributes.}
\label{tab:entities}
\begin{tabular}{@{}lll@{}}
\toprule
Kind & Participants & Attributes \\
\midrule
Atom             & ---                        & element, isotope, charge, implicit H, lone pairs, spin \\
Bond             & two atoms                  & order, charge, spin \\
\midrule
Dative bond      & donors, one acceptor       & order \\
Aromatic system  & set of atoms               & per-atom $\pi$ electrons, charge, spin \\
Multicenter bond & set of atoms               & per-atom electrons, charge, spin \\
Noncovalent bond & two atoms                  & kind \\
Stereo atom      & site atom, ordered ligands & class, configuration \\
Stereo bond      & site bond, ordered ligands & class, configuration \\
\bottomrule
\end{tabular}
\end{table}

\begin{figure}[t]
\begin{lstlisting}[language=EDN]
{:atoms [[:Fe "Fe#c+2#n3"]
         [:C1 "C#h"] [:C2 "C#h"] [:C3 "C#h"] [:C4 "C#h"] [:C5 "C#h"]
         [:C6 "C#h"] [:C7 "C#h"] [:C8 "C#h"] [:C9 "C#h"] [:C10 "C#h"]]
 :bonds [[:C1 :C2 :single] [:C2 :C3 :single] [:C3 :C4 :single]
         [:C4 :C5 :single] [:C5 :C1 :single]
         [:C6 :C7 :single] [:C7 :C8 :single] [:C8 :C9 :single]
         [:C9 :C10 :single] [:C10 :C6 :single]]
 :aromatic-systems [{:atoms [:C1 :C2 :C3 :C4 :C5]  :attrs "[1,1,1,1,1]#c-"}
                    {:atoms [:C6 :C7 :C8 :C9 :C10] :attrs "[1,1,1,1,1]#c-"}]
 :dative-bonds [{:donors [:C1 :C2 :C3 :C4 :C5]  :acceptor :Fe :attrs "3"}
                {:donors [:C6 :C7 :C8 :C9 :C10] :acceptor :Fe :attrs "3"}]}
\end{lstlisting}
\caption{Ferrocene \ce{Fe(C5H5)2} in the \umol\ notation. The structure contains two aromatic
systems and two dative bonds. \texttt{\#n3} records the six paired \textit{d} electrons of low-spin
iron(II). The cyclopentadienyl ligands feature symmetric atomic $\pi$ contributions
(\texttt{[1,1,1,1,1]}) and a delocalized negative charge (\texttt{\#c-}). Each ligand donates
3 electron pairs (6 electrons).}
\label{fig:dsl-ferrocene}
\end{figure}

\Cref{fig:dsl-edn} shows the topology and two overlays (aromatic system and stereo atom) of the
\textsc{l}-histidine zwitterion. The stereo ligands include an implicit hydrogen atom. The diborane
representation in \Cref{sec:primer} features two multicenter bonds. \Cref{fig:dsl-ferrocene}
includes two aromatic systems and two dative (coordination) bonds. The aromatic system specifies the
atomic $\pi$ contributions and its delocalized charge. We note that the carbon atoms of the
cyclopentadienyl ligands are equivalent, in contrast to the SMILES representation
\texttt{[cH-]1cccc1}, which must localize the charge on an arbitrary carbon atom, breaking the ring
symmetry. The total number of electrons in the aromatic system is the sum of the atomic
contributions minus the delocalized charge. A potential refinement of the representation model would
allow relations between relations, in this case, between an aromatic system and an atom. The
practicality of this additional indirection (reification) is open at present.

\section{Identity and Constraints}
\label{sec:constraints}

An entity carries attributes of two kinds: \emph{inherent fields} and \emph{constraints}. Inherent
fields such as the element of an atom, its charge, the order of a bond, or the per-atom $\pi$
contributions of an aromatic system were discussed in the previous section, see \Cref{tab:entities}
for the full listing. Inherent fields define an entity's identity, and they are always present,
although their values may be undetermined. In contrast, a \emph{constraint} is an assertable fact
about an entity, which leaves its identity unchanged. A constraint need not be present at all, and
an undetermined constraint is equivalent to its absence. Most constraints are derivable from the
relational structure, as \Cref{tab:incidence} shows. The diagonal entries contain the inherent
fields, while the off-diagonal entries display the constraints that one entity kind derives from its
incidence with another. Only the atom and bond rows are populated, since relations between overlays
are not part of the model.

\begin{table}[t]
\centering\small
\caption{Inherent fields (diagonal) and derivable constraints (off-diagonal) of entity kinds, shown
in the \umol\ notation of \Cref{sec:dsl}. \texttt{\#v} is the valence of an atom (sum of incident bond orders),
\texttt{\#D} is atom degree (number of bonds), \texttt{\#d} and \texttt{\#t} are donated and
accepted pair counts, \texttt{\#m} is multicenter valence. \texttt{\#a} denotes aromatic valence
($\pi$ contribution) for atoms and incidence to aromatic systems for bonds. \texttt{\#T} and
\texttt{\#C} indicate tetrahedral stereo atoms and cis--trans stereo bonds; they do not carry
configuration. Noncovalent bonds provide no derivable constraints at present and are omitted.}
\label{tab:incidence}
\setlength{\tabcolsep}{4pt}
\begin{tabular}{@{}l|cccccc@{}}
\toprule
 & atom & bond & dative & aromatic & multicenter & stereo \\
\midrule
atom        & \texttt{\#i\#c\#h\#n\#u\#s} & \texttt{\#v\#D} & \texttt{\#d\#t} & \texttt{\#a} & \texttt{\#m} & \texttt{\#T} \\
bond        &      & order \texttt{\#c\#u\#s} & --- & \texttt{\#a} & --- & \texttt{\#C} \\
dative      &      &      & order & --- & --- & --- \\
aromatic    &      &      &      & electrons \texttt{\#c\#u\#s} & --- & --- \\
multicenter &      &      &      &      & electrons \texttt{\#c\#u\#s} & --- \\
stereo      &      &      &      &      &      & class, configuration \\
\bottomrule
\end{tabular}
\end{table}

A derivable constraint has a derived side and an asserted side. On a concrete molecule its value is
obtained by projection, so that the aromatic valence of an atom is read from the aromatic system that
contains it; in a pattern the same constraint is asserted without needing to reproduce the exact
relational structure. The derived side is the analog of the SMILES string, and the asserted side
is the corresponding SMARTS property. The derived and asserted constraints behave identically
with respect to attribute matching; in both cases, the attribute lattice defines the matching rules,
see \Cref{sec:lattice}. Asserted constraints can be used to denote patterns or express relational
structure in external formats that do not support overlays.

In addition to projections of the relational structure onto its participants, \umol\ defines a set
of constraints familiar from the SMARTS vocabulary \cite{daylight} such as degree \texttt{\#D},
total degree \texttt{\#X}, total valence \texttt{\#V}, total hydrogens \texttt{\#H}, ring degree
\texttt{\#x}, and ring membership \texttt{\#R}. \Cref{fig:dsl-query} is a pattern for a
pyridine-type nitrogen whose atom string carries an inherent field and two constraints:
\texttt{\#h0} is inherent, \texttt{\#a1} is derivable from an aromatic system, and \texttt{\#R(6)1}
from the ring set. It matches pyridine and the pyridine-type nitrogen of quinoline, and rejects
pyrrole on the hydrogen count and imidazole on the ring size, whose nitrogen is otherwise of the
same type.

\begin{figure}[t]
\begin{lstlisting}[language=EDN]
{:atoms [[:n "N#a1#h0#R(6)1"] [:c1 "C#a1"] [:c2 "C#a1"]]
 :bonds [[:c1 :n "1#a"] [:n :c2 "1#a"]]}
\end{lstlisting}
\caption{A pattern for a pyridine-type nitrogen. The nitrogen carries an inherent field
(\texttt{\#h0}, no implicit hydrogen), a constraint derived from an aromatic system (\texttt{\#a1},
one $\pi$ electron contributed), and one derived from the ring set (\texttt{\#R(6)}, one ring of
six).}
\label{fig:dsl-query}
\end{figure}

The ring constraints require the definition of the ring set. \umol\ fixes the reference ring set as
the set of relevant rings, which corresponds to the union of all minimum cycle
bases~\cite{vismara1997}. The maximum ring size included in the reference ring set is fixed at 22.
The smallest set of smallest rings (SSSR)~\cite{plotkin1971} is not used because it is not
unique~\cite{berger2004}.

Two structures are the same when one is a relabeling of the other (\Cref{prin:identity}). Identity
and hashing of molecular structure thus require canonical labeling. For graph automorphism computation
and canonical labeling on edge-colored simple graphs, \umol\ uses an individualization--refinement solver
based on bliss~\cite{junttila2007,junttila2011} and sassy~\cite{anders2023} algorithms, and also includes
the sparse nauty algorithm from McKay and Piperno's nauty and Traces project~\cite{mckay2014},
extended with edge-weighted dispatch.
Since canonical labeling is a computationally expensive procedure, canonicalization is lazy, that
is, it is only applied on request. Two readings of ethanol that differ in the order of their atoms
are distinct under structural (ordinary) equality but equal under canonical equality.
\begin{lstlisting}[style=python]
ethanol = Molecule.from_smiles("CCO")
same    = Molecule.from_smiles("OCC")

ethanol == same              # False -- the atoms are stored in a different order
ethanol.canonical_eq(same)   # True -- one is a relabeling of the other
\end{lstlisting}

Reactions are canonicalized by the same operation. The identifiers a reaction's deltas use belong to
the reaction itself (\Cref{sec:reactions}), so canonicalization selects a frame for those identifiers
and transports the left-hand side and the deltas into it. Two rules that differ only in their
identifiers then share a canonical form, and reactions are compared and hashed like molecules.

\section{Validity and Chemistry Model}
\label{sec:validity}

A valid molecule is one which the user might wish to include in their work; all other molecules are
considered invalid, even if they are representable by the notation or the in-memory data structures,
see \Cref{prin:validity}. In this sense, validity is fundamentally a \emph{model-dependent}
property. Validity is often equated with molecule stability, which is tied to physical conditions
and experimental timescales. In evaluating validity, \umol\ distinguishes between physical
invariants and conformance to a specific model of valence, aromaticity, and stereochemistry, among
others. The invariants must be fulfilled unconditionally. Physical invariants include electron
conservation per atom, which relates the atom charge, its number of unpaired electrons and lone
pairs to the atomic contributions to localized bonds, dative bonds, aromatic systems, and
multicenter bonds. This is the extension of the electron counting schemes of Lewis and
Langmuir~\cite{langmuir1919}. On the other hand, a valence model might exclude open-shell or
hypervalent compounds and an aromaticity model might restrict the element scope \cite{openeye} and
choose H{\"u}ckel rule \cite{hueckel1931,hueckel1932,hueckel1937} or the Clar model
\cite{clar1972,liu2019} of aromaticity. The model specifications are bundled in the \emph{chemistry
model}, which can be specified on input or used for explicit validation. An example is given in
\Cref{sec:primer}. We will consider additional examples in the following.

\begin{figure}[t]
\begin{lstlisting}[language=TOML]
[N]
0 = [
    "N #n #u3",      # N atom, s2p3
    "N #c-3 #n4",    # N3-
]
1 = [
    "N #n2 #v",      # NX, NH
]
2 = [
    "N #n #v2 #a",   # C5H5N
    "N #u #v2 #a2",  # pyrrolyl radical
]
3 = [
    "N #n #v3",      # N2, NH3, NX3, HONO, N2O3, HN=NH, H2N-NH2
    "N #v3 #a2",     # C4H4NX, C4H4NH
]
4 = [
    "N #c+ #v4",     # [NX4]+, [NH4]+, [NO2]+, HONO2
]
\end{lstlisting}
\caption{Selection of admissible nitrogen states from the atom-typing valence model.
The atom types use the notation of \Cref{sec:dsl}.}
\label{fig:registry}
\end{figure}

The model is data. \Cref{fig:registry} is an excerpt from the atom-typing valence model, which
enumerates the admissible states of each element and localized valence as atom strings in the
notation of \Cref{sec:dsl}. Conformance to the valence model can utilize the attribute lattice:
an atom must be compatible with one of the rows, that is, there exists a concrete element of the
lattice that is included in both the input atom specification and one of the admissible atom types.
We discuss the attribute lattice in \Cref{sec:lattice}. In addition to the atom typing model
shown in \Cref{sec:primer}, a counts-based model is provided, which follows the approach of the
built-in validation scheme in RDKit~\cite{rdkit}. The counts model utilizes a valence table, which
provides target covalences for the admissible elements.

The chemistry model is consulted during resolution, which attempts to impute the atomic valence
states (including implicit hydrogen atoms, unpaired electrons, and lone pairs), aromatic systems,
and stereo atoms and bonds from the partial specification given by external formats such as SMILES.
If the provided input is insufficient to fix the molecular structure, resolution fails with an
\texttt{Underdetermined} result, while an inconsistent input produces a \texttt{Contradictory}
failure mode. Resolution may also be skipped on ingestion; the unstated attributes then remain
undetermined. Resolution does not apply kekulization, nor does it convert implicit hydrogen
annotations into explicit atoms; those operations alter the molecular constitution and must be
invoked separately by the user. Projection creates selected constraints from the resolved structure.

\section{Attribute Lattice}
\label{sec:lattice}

An attribute lattice describes the available, potentially partial information about an attribute,
which may range from concrete values, also referred to as \emph{ground}, to the undetermined value
(wildcard). We encounter partial information in two distinct contexts. An incomplete
description, for example from external input, is filled by resolution; a pattern (query) matches
multiple concrete values. Resolution is addressed in
\Cref{sec:validity}; we discuss matching in this section. For two members of the lattice $a$
and $b$, we write $a \prec b$ and draw an ascending line from $a$ to $b$ if all values $a$ admits
are also admitted by $b$, see also \Cref{prin:lattice} and \Cref{fig:lattice}. The wildcard $*$
admits all values ($a \prec *$ for any $a$) and is thus the top of the lattice. The empty set is
included in every set and is the bottom member of the lattice, denoted as $\bot$.

\begin{table}[t]
\centering\small
\caption{Lattice operations: meet $a \wedge b$, join $a \vee b$, match, and compatibility. $a$ and
    $b$ are members of the element lattice (upper panel) and aromatic valence lattice (\texttt{\#a},
    lower panel). \texttt{*} is the element wildcard. $\bot$ marks an empty meet when $a$ and $b$
    are incompatible. Atoms belonging to an aromatic system have \texttt{\#a}$n$ with $n \geq 0$,
    \texttt{\#a!} asserts that the atom belongs to no aromatic system, and \texttt{\#a*} leaves
    aromatic valence undetermined.}
\label{tab:lattice-ops}
\setlength{\tabcolsep}{5pt}
\begin{tabular}{@{}llllcc@{}}
\toprule
$a$ & $b$ & $a \wedge b$ & $a \vee b$ & $a$ matches $b$ & compatible \\
\midrule
\texttt{\{C,N\}}    & \texttt{\{N,O\}} & \texttt{N}    & \texttt{\{C,N,O\}}  & no  & yes \\
\texttt{\{C,N,O\}}  & \texttt{N}       & \texttt{N}    & \texttt{\{C,N,O\}}  & yes & yes \\
\texttt{*}          & \texttt{C}       & \texttt{C}    & \texttt{*}          & yes & yes \\
\texttt{C}          & \texttt{N}       & $\bot$        & \texttt{\{C,N\}}    & no  & no  \\
\midrule
\texttt{\#a*}       & \texttt{\#a1}    & \texttt{\#a1} & \texttt{\#a*}       & yes & yes \\
\texttt{\#a\{1,2\}} & \texttt{\#a2}    & \texttt{\#a2} & \texttt{\#a\{1,2\}} & yes & yes \\
\texttt{\#a1}       & \texttt{\#a2}    & $\bot$        & \texttt{\#a\{1,2\}} & no  & no  \\
\texttt{\#a!}       & \texttt{\#a1}    & $\bot$        & \texttt{\#a*}       & no  & no  \\
\bottomrule
\end{tabular}
\end{table}

The lattice operations formalize resolution and substructure matching. Whether a pattern $a$ admits
a value $b$ is matching (\Cref{prin:lattice}). Whether two partial descriptions $a$ and $b$ can be
satisfied at once is compatibility. Both are defined in terms of two operations, the \emph{meet} $a \wedge
b$ and the \emph{join} $a \vee b$. Meet and join are the greatest lower bound and least upper bound;
for element sets, these are intersection and union. $a$ matches $b$ when $a \wedge b = b$. Two members of the
lattice $a$ and $b$ are compatible if $a \wedge b \neq \bot$, that is, some concrete value is
admitted by both of them. \Cref{tab:lattice-ops} gives the lattice operations on the element lattice
and the lattice of aromatic valence values. Aromatic valence (\texttt{\#a}) is an integer value, but
\texttt{\#a0} and \texttt{\#a!} express different constraints. An atom with \texttt{\#a0} belongs to an aromatic
system and contributes no electrons to the delocalized set, as boron does in borepin \ce{C6H7B}; an
atom with \texttt{\#a!} belongs to no aromatic system, as boron does in boric acid \ce{B(OH)3}.
The results in the top row of \Cref{tab:lattice-ops} can be computed as follows.

\begin{lstlisting}[style=python]
from umol import Element, ElementForm

C_N = ElementForm.LitSet({Element("C"), Element("N")})
N_O = ElementForm.LitSet({Element("N"), Element("O")})

C_N.meet(N_O)             # N -- the only element both admit
C_N.join(N_O)             # {C,N,O} -- the least description admitting either
C_N.matches(N_O)          # False -- {N,O} admits O, and {C,N} does not
C_N.is_compatible(N_O)    # True -- N satisfies both
\end{lstlisting}

In \Cref{sec:validity}, we described resolution as refinement, which moves the input downward
within the lattice. Two failure modes of refinement are contradiction, when no ground value
satisfies both the input and the model, and undetermined result, when the model fails to
sufficiently refine the input to reach a ground value.

\section{Mutation}
\label{sec:mutation}

Reactions are a particular instance of manipulating molecules. Construction, transformations, and
reactions rely on a shared molecule mutation infrastructure, using \emph{edits} as the unit of
change. Edits are again data and can be inspected, stored, and replayed. Building methylamine from
ammonia takes three edits: adding a carbon atom, attaching it to the nitrogen by a single bond,
and updating the nitrogen's implicit hydrogen count.
\begin{lstlisting}[style=python]
from umol import AtomForm, AtomUpdate, BondForm, Edits, Molecule

ammonia = Molecule.from_smiles("N")

edits = Edits()
carbon = edits.add_atom(AtomForm.parse("C#h3"))
edits.add_bond(0, carbon, BondForm.parse("1"))
edits.update_atom(0, AtomForm.parse("N#h3"), AtomUpdate.parse("#h2"))

methylamine = ammonia.apply(edits)
\end{lstlisting}
No chemistry rules are enforced when applying edits: without the third edit, the implicit hydrogen
count remains unchanged. Validating the reaction products under a chemistry model is a separate
operation. The same sequence of edits written in the notation of \Cref{sec:dsl} is
\begin{lstlisting}
[{:atom {:add "C#h3"}}
 {:bond {:add [0 {:new 0} :single]}}
 {:atom {:modify [0 {:expect "#h3" :update "#h2"}]}}]
\end{lstlisting}
An entity created earlier in the same sequence is referred to as \texttt{\{:new 0\}}, since it has
no position in the original structure; adding an entity returns that handle. The returned handle can
be used to refer to the added entity in the subsequent edits. Applying a batch of edits produces a new
molecule with the requested changes, leaving the original molecule unchanged. If application fails,
an exception is raised.

Edits provide an imperative mutation interface for a given host molecule. They name the entities
already present in the host and generate new handles if necessary. A reaction must describe a
change to any molecule matched by its left-hand side. The reaction representation operates on
a stable, combined set of entity identifiers from the left-hand side and the deltas, as we
discuss in \Cref{sec:reactions}.

\section{Reactions}
\label{sec:reactions}

In \umol\ a reaction is encoded by a left-hand side (LHS) molecule and an ordered list of deltas,
which describe the applied changes. Only the LHS is stored; the right-hand side follows by applying
the deltas in order. The LHS may be a concrete molecule or a pattern, so reactions and reaction
rules share one representation (\Cref{prin:homoiconicity}). \Cref{fig:dsl-reaction} is such a
reaction, and \Cref{sec:primer} shows an example of applying a reaction to a host molecule. Deltas
add and remove entities as well as modify them, so the number of atoms and other entities need not
be conserved. The reaction below attaches a methyl group to ammonia.
\begin{lstlisting}[language=EDN]
{:lhs {:atoms [[:N "N#h3"]]}
 :deltas [{:atom {:add [:C "C#h3"]}}
          {:bond {:add [:N :C :single]}}
          {:atom {:modify [:N "#h2"]}}]}
\end{lstlisting}
The identifier \texttt{:C} is introduced by a delta and does not occur in the LHS, so the
correspondence between the two sides of the reaction is partial. Only the atoms carried over from
the LHS are related to atoms of the product.

The same three changes are written as edits in \Cref{sec:mutation}. An edit names an entity by its
position in the host it will be applied to, or by a handle such as \texttt{\{:new 0\}} for an entity
added earlier in the same sequence. A delta names an entity by an identifier that belongs to the
reaction. The LHS supplies those identifiers, and a delta that adds an entity extends the same set,
as \texttt{:C} does above. A reaction is therefore self-contained. Deltas invert and normalize, and
reactions reverse and compose without a concrete molecule available. Edits offer none of these
operations, because their positional references are resolved only when a host is supplied.

A reaction may equivalently be written as the superimposed graph of its two sides, in which each
entity is either unchanged or carries the verb that changes it. The condensed graph of
reaction~\cite{fujita1986,nugmanov2019}, reaction SMARTS and SMIRKS~\cite{daylight}, and the left,
context, and right sections of M{\O}D rule files~\cite{mod} all use that form. The two forms are
interconvertible, and a reaction can be built from its two sides together with an atom
correspondence, so an existing collection of rules need not be rewritten by hand.

A reaction is applied by matching its LHS against the host. Each match converts the deltas into
edits on the matched entities, which are then applied as one batch to a copy of the host. Each
applicable match yields a product molecule; \emph{tracked} application also returns a
correspondence from the host to the product. The extended dangling condition of \Cref{prin:dpo}
constrains the rule: the deletion of an atom while leaving one of its bonds or overlays is
rejected.

Reactions compose. Composition of rules over the common subgraphs of their facing sides is the
concurrent rule construction of algebraic graph transformation~\cite{ehrig2006}, developed for
chemical reaction rules in M{\O}D~\cite{andersen2013,mod}. Given
two reactions applied in sequence, \umol\ returns one composite reaction for every way the second
can reuse what the first produced, and the two are not required to share anything. Composing
the ionization of methyl bromide with the capture of the resulting cation by water gives two
composites. In the first, the second reaction consumes the cation that the first produced, and the
composite is the substitution, with three atoms on its LHS. In the second the overlap is
empty: the composite ionizes one molecule while capturing a cation that was already present, and its
LHS is the two patterns side by side, four atoms in total. Two steps that touch unrelated
parts of a molecule are therefore not a special case but the overlap of size zero. An overlap is
admissible when the attributes of the shared entities are compatible (\Cref{sec:lattice}) and
neither application leaves an entity dangling.

\section{Conclusion}
\label{sec:conclusion}

The commitments of \Cref{sec:principles} carry trade-offs. The separation of topology and overlays
is required for the algebraic properties of graphs and relations to hold, and the attribute lattice
enables a consistent treatment of all entities with respect to matching and reactions. However, the
result is eight entity kinds instead of two (atoms and bonds) and simple integers wrapped in a
lattice type to express an atomic charge. The notation, while more expressive, is considerably
longer than the SMILES string for a molecule of similar size. A compact interface or an economical
notation are not the primary goal of the \umol\ library design, which prioritizes a strict
separation of concerns and an explicit specification. These trade-offs are motivated by the
assumption that convenient interfaces can be built on explicit and verifiable behaviors, and not the
reverse. The \umol\ library interface thus demands more of the user: resolution requires a chemistry
model, substructure search algorithms carry an algorithm selector, and canonicalization must be
explicitly requested. The utility of this assumption is, like all chemical theory, subject to
experimental validation.

\section*{Acknowledgments}
I owe a debt of gratitude to present and former Dayhoff Labs colleagues, specifically, Steve
Crossan, Josh Goldford, John Hymel, Toni Lee, Sam Maddrell-Mander, Sam Marks, Daniel Martin-Alarcon,
Alex Mathiasen, Derek Metcalf, Jason Rocks, Harrison Smith, Olga Taran, Dat Truong, Johnathan
Withaker, and Dariia Yehorova, for their support and interest in this project. Financial support by
Dayhoff Labs is gratefully acknowledged.

\section*{Tool Use}
The implementation of a large library would not have been possible without the participation of
coding agents, specifically GPT-5.5 through GPT-6.1 Sol, Claude 3.5 through Claude Fable 5.2,
and Gemini Neon. I reviewed all code commits; any program bugs and errors are mine.

\section*{Availability}

\umol\ is available at \url{https://github.com/dayhofflabs/umol} under a permissive license (dual
Apache-2.0 and MIT). This paper describes version 0.12.0. The Python bindings used in the listings are
distributed as \texttt{umol-py} and imported as \texttt{umol}; the normative specification of the
notation summarized in \Cref{sec:spec} is distributed with the library.

\printbibliography

\clearpage
\appendix

\titleformat{\section}
  {\large\sffamily\bfseries\color{ink}}
  {Appendix~\thesection}
  {0.7em}
  {}

\section{The Rust Interface}
\label{sec:rust-primer}

The Python bindings track the Rust library closely, and almost every operation of \Cref{sec:primer}
has a Rust counterpart. This appendix collects the corresponding calls and illustrates their use.
For brevity, the Rust code examples are written as snippets from \texttt{Result}-returning functions
and thus use the compact try operator \texttt{?}. If used in free-standing scripts or outside of
error-handling functions, the latter should be replaced by \texttt{unwrap()} method calls or explicit
error handling.

\umol\ is organized as a workspace of crates, of which five cover the operations shown here:
\crate{umol-graph}, which implements ingestion, export, resolution, validation, transformations, and
fingerprints; \crate{umol-graph-ir}, which provides the underlying data types for molecules, reactions,
and their attributes; \crate{umol-graph-core}, which provides the chemistry-independent graph data
structures and algorithms; \crate{umol-edn}, which implements the EDN notation reader and writer;
and \crate{umol-io}, which provides format readers for external formats and depictions.
\begin{lstlisting}[language=TOML]
[dependencies]
umol-edn = "0.12.0"
umol-graph = "0.12.0"
umol-graph-core = "0.12.0"
umol-graph-ir = "0.12.0"
umol-io = "0.12.0"
\end{lstlisting}

\paragraph{Reading SMILES.} \texttt{ingest\_smiles} and \texttt{ingest\_smiles\_unresolved} read a
SMILES string with and without resolution.
\begin{lstlisting}[language=Rust]
use umol_graph::ingest;

let mol = ingest::ingest_smiles("CCO")?;
let unresolved = ingest::ingest_smiles_unresolved("CCO")?;
\end{lstlisting}

\paragraph{Reading \umol\ notation.} Structures in the notation are read with the standard
\texttt{parse} method.
\begin{lstlisting}[language=Rust]
use umol_graph_ir::ir::Molecule;

let diborane: Molecule = r#"
  {:atoms ["B" "H" "B" "H" "H" "H" "H" "H"]
   :bonds [[0 4 "1"] [0 5 "1"] [2 6 "1"] [2 7 "1"]]
   :multicenter-bonds [{:atoms [0 1 2] :attrs "[1,1,0]"}
                       {:atoms [0 3 2] :attrs "[0,1,1]"}]}"#.parse()?;
\end{lstlisting}

\paragraph{Writing \umol\ notation.} \texttt{to\_string} writes a molecule in the notation.
Converting it to \texttt{MoleculeDsl} with \texttt{MoleculeDefaults::concrete()} gives a more
compact form that leaves out default values.
\begin{lstlisting}[language=Rust]
use umol_graph_ir::dsl::{MoleculeDefaults, MoleculeDsl};
use umol_graph_ir::ir::FromIr;

let text = mol.to_string();
let compact = MoleculeDsl::from_ir(&mol, &MoleculeDefaults::concrete()).to_string();
\end{lstlisting}
\texttt{MoleculeDsl} also holds the keywords and atom aliases, so they survive a round trip.
\begin{lstlisting}[language=Rust]
use umol_edn::FromEdn;

let (mol, metadata) = MoleculeDsl::from_edn_str(&text)?.into_parts();
let text = MoleculeDsl::new(mol, metadata)?.to_string();
\end{lstlisting}

\paragraph{Writing SMILES.} SMILES is written with \texttt{export::export\_smiles}.
\begin{lstlisting}[language=Rust]
use umol_graph::export;

let smiles = export::export_smiles(&mol)?;
\end{lstlisting}

\paragraph{Choosing a chemistry model.} \texttt{ingest\_smiles\_with} reads SMILES under a given
chemistry model and also takes the SMILES input and resolution settings. The listing builds the
strict model of \Cref{sec:primer}.
\begin{lstlisting}[language=Rust]
use std::borrow::Cow;
use umol_graph::ingest::ingest_smiles_with;
use umol_graph::ops::model::{
    ChemistryModel, ValenceCandidateSource, ValenceModel, ValenceTieBreak,
};
use umol_graph::ops::resolve::ResolveConfig;
use umol_graph::ops::valence::AtomTypeRegistry;
use umol_io::smiles::SmilesIoConfig;

let registry = AtomTypeRegistry::from_toml_str(
    "[P]\n3 = [\"P #n #v3\"]\n\n[F]\n1 = [\"F #n3 #v\"]",
)?;
let strict = ChemistryModel {
    valence: ValenceModel {
        candidates: ValenceCandidateSource::AtomTyping { registry: Cow::Owned(registry) },
        tie_break: ValenceTieBreak::Strict,
    },
    ..ChemistryModel::default()
};

let io = SmilesIoConfig::opensmiles();
let accepted = ingest_smiles_with("FP(F)F", &io, &strict, &ResolveConfig::default())?;
let refused = ingest_smiles_with("FP(F)(F)(F)F", &io, &strict, &ResolveConfig::default());
// Err(Contradiction: no atom-typing match)
\end{lstlisting}

\paragraph{Substructure search.} In Rust, substructure search and reaction application require an
explicit algorithm configuration: the matching representation, the subgraph isomorphism algorithm,
the ring perception algorithm (\Cref{sec:constraints}), the automorphism algorithm as well
as symmetry-reduction flags.
\begin{lstlisting}[language=Rust]
use umol_graph_core::{
    AutomorphismAlgorithm, RelevantCycleEnumerationAlgorithm, SubgraphIsomorphismAlgorithm,
};
use umol_graph_ir::ir::{SubstructureMatchAlgorithm, SubstructureMatchConfig};

let pattern: Molecule = r#"{:atoms ["O"]}"#.parse()?;
let config = SubstructureMatchConfig {
    match_algorithm: SubstructureMatchAlgorithm::GraphAndOverlays,
    subgraph_isomorphism_algorithm: SubgraphIsomorphismAlgorithm::BitsetRi,
    relevant_cycle_algorithm: RelevantCycleEnumerationAlgorithm::Vismara,
    automorphism_algorithm: AutomorphismAlgorithm::TrailIr,
    reduce_pattern_symmetry: false,
    reduce_host_symmetry: false,
};
let matches = pattern.substructure_matches(&mol, config);
\end{lstlisting}

\paragraph{Fingerprints.} Fingerprints are computed with \texttt{EcfpFeaturizer}, then folded and
compared as in Python.
\begin{lstlisting}[language=Rust]
use umol_graph::fingerprint::EcfpFeaturizer;

let ecfp = EcfpFeaturizer::new(2);    // ECFP4
let a = ecfp.featurize(&ingest::ingest_smiles("CCO")?)?.fold(2048)?;
let b = ecfp.featurize(&ingest::ingest_smiles("COC")?)?.fold(2048)?;
let similarity = a.tanimoto(&b)?;
\end{lstlisting}

\paragraph{Combining and splitting.} The calls are the same as in Python.
\begin{lstlisting}[language=Rust]
let ammonia = ingest::ingest_smiles("N")?;
let hydrogen_chloride = ingest::ingest_smiles("Cl")?;
let combined = ammonia.combine(&hydrogen_chloride);
let components = combined.split();    // one product molecule per component
\end{lstlisting}

\paragraph{Reaction application.} Reaction application takes the same configuration as substructure
search.
\begin{lstlisting}[language=Rust]
use umol_graph::ingest;

let rule = ingest::ingest_reaction_smiles(concat!(
    "[CH3:1][C:2](=[O:3])[CH2:4][CH2:5][C:6](=[O:7])[CH3:8]>>",
    "[CH3:1][c:2]1[cH:4][cH:5][c:6]([CH3:8])[o:3]1.[OH2:7]"))?;
let diketone = ingest::ingest_smiles("CC(=O)CCC(=O)C")?;
for product in rule.apply(&diketone, config)? {
    println!("{}", product?);
}
for application in rule.tracked_apply(&diketone, config)? {
    let (product, correspondence) = application?;
    println!("{}", product);
}
\end{lstlisting}
\texttt{react} accepts a single molecule or an array of reactants, so Rust needs no separate
\texttt{react\_all}. Each match yields a list of products.
\begin{lstlisting}[language=Rust]
use umol_graph_ir::ir::React;

for products in diketone.react(&rule, config)? {
    let products = products?;    // one Vec<Molecule> per match
}
let with_reagent = [first, second].react(&rule, config)?;
\end{lstlisting}

\paragraph{Composing reactions.} In Rust, \texttt{compose} takes the common subgraph algorithm as an
argument; Python uses a default. The overlaps are found either as cliques of the modular
product~\cite{bron1973} or by backtracking over partial mappings~\cite{mcgregor1982}.
\begin{lstlisting}[language=Rust]
use umol_graph_core::algorithms::common_subgraph::CommonSubgraphEnumerationAlgorithm;

let composites = first.compose(
    &second,
    CommonSubgraphEnumerationAlgorithm::ModularProductBacktracking,
);
\end{lstlisting}

\newpage

\section{Glossary}
\label{sec:glossary}

Terms are given in the sense used in this paper; the cross-reference points to where each is
introduced.

\begin{description}[style=nextline,leftmargin=1.5em,font=\normalfont\itshape]

\item[aromatic system] An overlay representing a delocalized $\pi$ system. Its attributes include
the $\pi$-electron contributions of the participating atoms. \Cref{prin:overlays}

\item[aromatic valence] The $\pi$-electron contribution of an atom to its aromatic system, for
example, one for a pyridine-type and two for a pyrrole-type nitrogen. \Cref{prin:constraints}

\item[attribute lattice] The values an attribute may take (literals, sets of admissible values, and
the wildcard), ordered by set inclusion. \Cref{prin:lattice}

\item[bond] An edge of the molecular topology: a localized single, double, or triple bond. Dative,
multicenter, and noncovalent bonds are overlays. \Cref{prin:topology}

\item[canonical labeling] An atom numbering that gives isomorphic structures the same form; used for
identity tests and hashing. \Cref{prin:identity}

\item[chemistry model] The rules that decide validity, such as valence rules, the aromaticity model,
and admissible stereo kinds; used in resolution and validation. \Cref{prin:validity}

\item[combine] Merging two structures into one, for example, the two reactants of a bimolecular
reaction. See also split. \Cref{sec:primer}

\item[constraint] A property of an entity, such as degree or ring membership, that does not
contribute to its identity. An undetermined constraint is equivalent to an absent one. See also
inherent field. \Cref{sec:constraints}

\item[correspondence] A map between the entities of two structures, for example, from a pattern to
its match in a host, or from a host to a reaction product. \Cref{sec:primer}

\item[covalence] The number of electrons an atom gains by sharing: its localized valence and implicit
hydrogen count, plus one if it contributes a single $\pi$ electron to an aromatic system. The term
follows Langmuir~\cite{langmuir1919}. \Cref{sec:validity}

\item[dangling condition] The requirement that a reaction rule deleting an atom or bond also delete every
bond and overlay in which that atom participates; extended here from edges to overlays.
\Cref{prin:dpo}

\item[delta] A change in a reaction: adding, removing, or modifying an atom, bond, or overlay. Deltas
refer to entities by identifiers that belong to the reaction, and every delta has an inverse.
\Cref{prin:delta}

\item[double-pushout rewriting] The construction from algebraic graph transformation that defines how
a reaction rule applies to a molecule and how rules compose. \Cref{prin:dpo}

\item[edit] A change to a given molecule that refers to entities by their position in it. A list of
edits is applied as a whole or not at all.
\Cref{sec:mutation}

\item[EDN] The extensible data notation of the Clojure language, used as the outer envelope of the
\umol\ notation. \Cref{sec:dsl}

\item[entity] An atom, bond, or overlay. \Cref{sec:entities}

\item[ground term] A structure in which every attribute has a concrete value, that is, a molecule in
the ordinary sense. \Cref{prin:lattice}

\item[homoiconicity] Molecules and patterns share one notation and one data type, and so do concrete
reactions and reaction rules. \Cref{prin:homoiconicity}

\item[hyperedge] An edge that joins any number of atoms; the underlying form of an overlay.
\Cref{prin:overlays}

\item[inherent field] An attribute that defines an entity's identity, such as element or charge. It
is always present, although its value may be undetermined. See also constraint.
\Cref{sec:constraints}

\item[meet, join] The greatest lower bound and least upper bound of two attribute values: their
intersection and union under set inclusion. \Cref{prin:lattice}

\item[molecular structure] A molecular topology together with its overlays. \Cref{prin:overlays}

\item[molecular topology] The attributed undirected simple graph of atoms and localized bonds; used
interchangeably with \emph{molecular graph}. \Cref{prin:topology}

\item[overlay] A typed, attributed hyperedge for a structural feature outside the topology: aromatic
systems, stereo atoms and bonds, and dative, multicenter, and noncovalent bonds. Overlays of one kind
form a relation set. \Cref{prin:overlays}

\item[participants] The atoms or bonds that an overlay joins, for example, the ring atoms of an
aromatic system or the site and ligands of a stereo atom. \Cref{sec:entities}

\item[pattern] A structure with at least one attribute given as a set of admissible values or a
wildcard. Molecules that refine a pattern match it. \Cref{prin:homoiconicity}

\item[projection] Projection reduces a molecular description by replacing selected overlays with
constraints and omitting recoverable defaults.
\Cref{sec:primer}

\item[reaction] A left-hand side together with an ordered list of deltas. The left-hand side is a
single structure, possibly with several disconnected components. \Cref{prin:dpo}

\item[refinement] Replacing a value by a more specific one, for example, $\{\el{C},\el{N}\}$ by
$\el{N}$. Matching and resolution are both defined by refinement. \Cref{prin:lattice}

\item[relation set] All overlays of one kind, read as a table with one row per overlay listing its
participants and attributes. \Cref{prin:overlays}

\item[resolution] Filling in what an input format such as SMILES leaves unstated: implicit hydrogens,
unpaired electrons, lone pairs, aromatic systems, and stereo atoms and bonds. Resolution is
refinement in the attribute lattice. \Cref{sec:lattice}

\item[split] The decomposition of a structure into its connected components. \Cref{sec:primer}

\item[stereo atom, stereo bond] Overlays that hold the configuration of an atom or a bond with respect
to an ordered list of ligands. The stereo site does not need to be stereogenic; nonstereogenic or
prostereogenic sites can be represented as well. \Cref{prin:overlays}

\item[tracked] Said of splitting and reaction application when they also return a correspondence.
\Cref{sec:reactions}

\item[validity] Whether a structure is acceptable as a molecule. Physical invariants such as electron
balance always apply; valence, aromaticity, and stereo rules come from the chemistry model.
\Cref{prin:validity}

\end{description}

\newpage

\section{Notation Reference}
\label{sec:spec}

This appendix summarizes the notation of \Cref{sec:dsl} and lists the hash tags for atom and bond
attributes; the normative grammar is distributed with the library. In the grammar below,
\texttt{::=} introduces a definition, \texttt{|} separates alternatives, and a trailing \texttt{*}
means zero or more repetitions. All other symbols appear as written.

\paragraph{Envelope.} A molecule is an EDN map with the required \texttt{:atoms} key
and the optional \texttt{:bonds} and overlay keys \texttt{:dative-bonds}, \texttt{:aromatic-systems},
\texttt{:multicenter-bonds}, \texttt{:noncovalent-bonds}, \texttt{:stereo-atoms}, and
\texttt{:stereo-bonds} (\Cref{fig:dsl-edn}). A reaction is a map of a left-hand side and a vector
of deltas (\Cref{fig:dsl-reaction}).
\begin{lstlisting}
molecule-map ::= { :atoms atom-list  optional-section* }
reaction-map ::= { :lhs molecule-map  :deltas [ delta* ] }
delta        ::= { entity-keyword { :add entry
                                  | :remove ref
                                  | :modify [ ref partial-string ] } }
\end{lstlisting}
An atom entry is an attribute string, optionally paired with a name in a two-element vector. A bond
entry is a vector of two atom references (indices or names) and a bond string. The long form is a
map, like the overlay entries, with an optional \texttt{:id} key.
\begin{lstlisting}
atom-entry ::= "atom-string" | [ name "atom-string" ]
bond-entry ::= [ atom-ref atom-ref bond-spec ]
             | { :atoms [ atom-ref atom-ref ] :attrs bond-spec }
atom-ref   ::= integer | name
\end{lstlisting}
Overlay entries follow the map spelling with their own participant keys: \texttt{:atoms} for aromatic
systems and multicenter bonds, \texttt{:donors} and \texttt{:acceptor} for dative bonds,
\texttt{:ligands} and \texttt{:site} for stereo entities. Each carries an \texttt{:attrs} string.

\paragraph{Values.} A value in an attribute string is a literal (\texttt{3}, \texttt{F}), a set in
braces (\texttt{\{1,2\}}), or the wildcard \texttt{*}; finite sets can also be written as exclusions
(\texttt{!H}). These are the members of the value lattice of \Cref{tab:lattice-ops}.

\paragraph{Attributes.} Each attribute string has a leading attribute (element for atoms, numerical
order for bonds) and a set of optional attributes (fields and constraints), which are introduced by
single-letter hash tags. See \Cref{tab:atom-tags} for atom attribute strings and
\Cref{tab:bond-tags} for bond attribute strings. For numerical attributes, the literal \texttt{1}
may be omitted, that is, \texttt{\#h1} and \texttt{\#h} mean the same. Similarly, for the charge
attributes, \texttt{\#c+} and \texttt{\#c-} denote charges of $+1$ and $-1$. Some special values use
symbols. \texttt{\#i=} represents the natural isotope composition. The symbol \texttt{+} on
\texttt{\#a}, \texttt{\#m}, \texttt{\#R}, \texttt{\#T}, or \texttt{\#C} asserts the property
without fixing its value, and \texttt{!} asserts its absence: \texttt{\#a+} matches any aromatic
atom, \texttt{\#a!} only atoms outside aromatic systems, and \texttt{\#a*} both. Common bond
attribute strings can be represented by keywords, for example,
\texttt{"1"} is equivalent to \texttt{:single}, \texttt{"2"} corresponds to \texttt{:double}, and
\texttt{"1\#a"} (single localized bond coincident with an aromatic system) can be written as
\texttt{:aromatic}.

\begin{table}[h]
\centering\small
\caption{Hash tags for atom attributes.}
\label{tab:atom-tags}
\begin{tabular}{@{}ll@{}}
\toprule
Tag & Attribute \\
\midrule
\texttt{\#i} & isotope mass; \texttt{\#i=} for the natural isotopic composition \\
\texttt{\#c} & formal charge \\
\texttt{\#h} & implicit hydrogen count \\
\texttt{\#n} & lone pairs \\
\texttt{\#u} & unpaired electrons \\
\texttt{\#s} & spin multiplicity, $2S+1$ \\
\texttt{\#v} & localized valence: sum of all incident bond orders \\
\texttt{\#d} & dative pairs donated \\
\texttt{\#t} & dative pairs accepted \\
\texttt{\#a} & aromatic $\pi$ contribution \\
\texttt{\#m} & multicenter valence \\
\texttt{\#T} & tetrahedral stereo \\
\midrule
\texttt{\#D} & degree: number of neighbors \\
\texttt{\#X} & total degree: degree plus implicit hydrogens \\
\texttt{\#V} & total valence: localized, implicit, aromatic and multicenter \\
\texttt{\#x} & ring degree: number of ring bonds \\
\texttt{\#y} & ring valence: bond orders of ring bonds \\
\texttt{\#H} & total hydrogens: implicit plus explicit neighbors \\
\texttt{\#R} & ring membership; \texttt{\#R(\textit{n})} counts rings of size \textit{n} \\
\bottomrule
\end{tabular}
\end{table}

\begin{table}[h]
\centering\small
\caption{Hash tags for bond attributes.}
\label{tab:bond-tags}
\begin{tabular}{@{}ll@{}}
\toprule
Tag & Attribute \\
\midrule
\texttt{\#c} & formal charge on the bond \\
\texttt{\#u} & unpaired electrons on the bond \\
\texttt{\#s} & spin multiplicity on the bond \\
\texttt{\#a} & membership of an aromatic system \\
\texttt{\#R} & ring membership; derived \\
\texttt{\#C} & cis/trans stereo \\
\bottomrule
\end{tabular}
\end{table}

\end{document}